\documentclass[twocolumn]{openjournal}

\usepackage[utf8]{inputenc}
\usepackage[english]{babel}
\usepackage{graphicx}   
\usepackage{amsmath}    
\usepackage{amssymb}    
\usepackage{xcolor}     
\usepackage{xspace}
\usepackage{orcidlink}

\usepackage{hyperref}
\hypersetup{
    unicode,
    colorlinks=true,
    linkcolor=linkcolor,
    citecolor=linkcolor,
    filecolor=linkcolor,
    urlcolor=linkcolor,
}
\usepackage{color,colortbl}
\definecolor{linkcolor}{rgb}{0.0,0.3,0.5}
\usepackage{tensind}
\tensordelimiter{?}
\DeclareGraphicsExtensions{.bmp,.png,.jpg,.pdf}
\usepackage{verbatim}
\usepackage[normalem]{ulem}
\usepackage{orcidlink}
\usepackage{soul}

\newcommand{\quokka}{\textsc{Quokka}\xspace}
\newcommand{\microphysics}{\textsc{Microphysics}}
\newcommand{\jaff}{\textsc{JAFF}\xspace}
\newcommand{\ev}{\ensuremath{\mathrm{eV}}}

\newcommand{\chat}{\ensuremath{\hat{c}}}

\addto\extrasenglish{%
}

\shorttitle{Photochemistry in Quokka}

\begin{document}

\title{A new method for multigroup radiation transport and photochemistry implemented in \quokka}

\author{James Watt
\orcidlink{0009-0000-0418-8571}
}
\email{James.Watt@anu.edu.au}
\affiliation{Research School of Astronomy and Astrophysics, Australian National University, Canberra, ACT 2611, Australia
}

\author{Chong-Chong He
\orcidlink{0000-0002-2332-8178}
}
\email{Chongchong.He@anu.edu.au}
\affiliation{Research School of Astronomy and Astrophysics, Australian National University, Canberra, ACT 2611, Australia}

\author{Anish Sarkar
\orcidlink{0009-0006-6879-8751}
}
\affiliation{Research School of Astronomy and Astrophysics, Australian National University, Canberra, ACT 2611, Australia}

\author{
Benjamin Wibking
\orcidlink{0000-0003-3175-2291}
}
\affiliation{The Observatories of the Carnegie Institution for Science, 813 Santa Barbara St., Pasadena, CA 91101, USA}

\author{Mark R. Krumholz
\orcidlink{0000-0003-3893-854X}
}
\affiliation{Research School of Astronomy and Astrophysics, Australian National University, Canberra, ACT 2611, Australia}

\begin{abstract}
Radiation from massive stars drives the chemistry, heating and dynamics of the interstellar medium. Simulating this feedback requires coupling radiation transport to stiff, non-equilibrium chemistry. We present a method that couples photochemistry to multigroup radiation hydrodynamics in the open-source, GPU-accelerated \quokka code. We split the radiation into low-frequency groups that can come into equilibrium with dust and dominate radiation pressure feedback and high-frequency groups that drive chemistry and ionization feedback. The former exchange energy and momentum with matter through a two-stage implicit-explicit scheme that recovers the correct radiation flux and force in optically thick media. The latter are handled with a two-stage explicit transport scheme followed by a linearly implicit Rosenbrock solve that simultaneously evolves photon and species number densities and gas temperature, conserving photons to high precision. Our implementation supports arbitrary radiation bands and chemical networks, including networks generated automatically by \jaff. We present a wide range of tests demonstrating the accuracy of our method, including the Str\"omgren sphere with and without a reduced speed of light and the D-type expansion of dusty \ion{H}{2} regions with radiation pressure driving on an adaptive mesh, demonstrating the ability of our method to capture both photochemical and radiation pressure feedback. Our scheme is also highly efficient: it imposes no additional time step constraints beyond the standard Courant condition, the photochemical update adds only $\approx 60\%$ to the cost of radiative transfer alone, and a full radiation plus chemistry subcycle takes $\approx 7.4$~ns per zone on one GCD of an AMD MI250X GPU.
\end{abstract}


\maketitle

\section{Introduction} \label{sec:intro}

Radiation plays a crucial role in a wide variety of astrophysical phenomena. Radiative feedback regulates star formation, shapes the interstellar medium (ISM) of galaxies, disrupts star clusters over time, and drives the reionization of the intergalactic medium. Radiation also sets the chemistry of the gas, which in turn sets the cooling rate and the opacity. Capturing this in a hydrodynamic simulation requires solving the radiative transfer (RT) equation simultaneously with the equations of hydrodynamics and a non-equilibrium chemical network. When the radiation carries significant momentum, these equations of radiation hydrodynamics (RHD) only produce the correct limiting behavior in all regimes if they include relativistic correction terms up to $O(v^2/c^2)$ in the radiation-matter coupling due to dust continuum absorption and emission, even in non-relativistic flows \citep{KrumholzEtAl_OVC_2007}.

Solving this coupled system is challenging because it is stiff. The radiation transport timescale is the light-crossing time of a cell, which is far shorter than the hydrodynamic timescale. Matter-radiation coupling and chemistry have their own short timescales. Therefore, RHD codes operator split the hydrodynamics from the radiation and the chemistry. The fluid is advanced explicitly with a conservative scheme and the radiation and the chemistry are then updated separately, using one of several possible strategies for dealing with the stiffness of the radiation and chemistry part of the problem compared to the hydrodynamic part.

This stiffness necessitates several choices. Firstly, one needs to decide how to discretize the radiation field in angle. Discrete ordinate methods \citep{OrdinateMethod1, Peter23a, Peter25a} discretize the radiation transport equations in space, time and a finite number of angular directions. Ray tracing methods \citep[e.g.,][]{RayTracing1, KrumholzEtAl2007HII, RayTracing2} represent radiation from a small number of point sources as a set of rays that are traced through the simulation domain. Monte Carlo methods \citep{MCRT1, MCRT2} represent the radiation field as a set of photon packets that are propagated through the domain. Moment methods \citep[e.g.,][]{KrumholzEtAl_OVC_2007, AubertTeyssier2008, Jiang12a, SkinnerOstriker2013, Menon22a} take moments of the radiation transport equation and integrate the angular information out to obtain a set of equations for the first one or more moments of the radiation field, which are then closed with an approximate relation or additional calculation for the next-highest moment. Some schemes combine several of these strategies to treat different parts of the radiation field \citep{RosenEtAl2017}.

Second, one must decide whether to treat the speed of light as finite or infinite. The latter choice corresponds to solving the time-independent transport equation, in which case the radiation field does not need to be stored at all. For a finite speed of light, one has to decide whether the transport is implicit or explicit. Implicit transport has no timestep restriction \citep{GonzalezEtAl2007, ReynoldsEtAl2009}. However, it requires a global solve, which is costly and hard to make efficient on GPUs. Explicit transport avoids the global solve but its timestep is limited by the light-crossing time of a cell. Explicit methods therefore adopt a reduced speed of light approximation to make the timestep reasonable \citep{GnedinAbel2001, AubertTeyssier2008, He26c}.

Lastly, the choice of the time integration scheme determines how the transport and the radiation-matter exchange are combined. Options in use in the literature include strong-stability-preserving Runge-Kutta schemes such as RK2-SSP \citep{RK2SSP, WibkingKrumholz2022}, implicit-explicit Runge-Kutta schemes such as the PD-ARS method used in \quokka \citep{AscherEtAl1997, McClarrenEtAl2008, ChuEtAl2019, HeEtAl2024_IMEX}, and predictor-corrector-type schemes \citep{Howell03a, Castro}.

Chemistry adds two further choices. The first is how the chemistry itself is updated. Complex networks generally need a full, error-controlled ODE solver \citep{AnninosEtAl1997, GrassiEtAl2014, RichingsEtAl2014}, but a simple backward-Euler step suffices for the simplest networks \citep{AubertTeyssier2008}. Some photochemistry codes such as \textsc{RAMSES-RT} and \textsc{AREPO-RT} operator split the radiation-matter exchange and photochemistry \citep{RosdahlEtAl2013, KannanEtAl2019, Peter23a}, updating the species, the gas energy and the photon densities in turn, rather than as a single coupled system. As a result, they do not conserve photons exactly.


To date, however, none of the published RHD schemes combine a number of desirable features, including (1) the ability to simulate radiation across a wide frequency range, including both the lower frequencies that tend to dominate radiation pressure forces in opaque, dusty systems and the higher frequencies that drive chemical processes such as ionization, (2) accurate behavior over a wide range of optical depth, from transparent to opaque media, (3) integration of radiation transport with chemistry in a way that conserves photon number, and (4) the ability to run efficiently on modern GPU hardware. This paper aims to fill that gap. We present a method that couples non-equilibrium photochemistry to multigroup radiation hydrodynamics in \quokka \citep{WibkingKrumholz2022} and runs on both CPUs and GPUs. Our scheme combines a time-dependent moment method with explicit transport, using methods that preserve accuracy across a wide range of optical depths. The chemistry is solved with an error-controlled ODE solver that simultaneously updates radiation fields, guaranteeing photon conservation. We complement this work with a companion paper \citep{SarkarEtAl2027} that introduces \jaff, a cross-platform framework for generating chemical networks and Jacobians from different formats (e.g.\ \textsc{KROME} and \textsc{KIDA}) and automatically generating the corresponding \quokka code, with GPU decorators. We validate our implementation with a sequence of tests and discuss the performance of the code.

The rest of the paper is organized as follows: Section~\ref{sec:methods} describes the equations, the reduced speed of light approximation, the operator splitting and the photochemistry solver. Section~\ref{sec:performance} presents the computational performance. Section~\ref{sec:tests} presents the tests. Section~\ref{sec:conclusions} summarizes our results.

\section{Methods} \label{sec:methods}

\subsection{Equations of radiation-hydrodynamics} \label{sec:methods:eqns}

We begin by writing the two-moment equations of radiation hydrodynamics (RHD) in the inertial (lab) frame:
\begin{equation}
    \frac{\partial \mathsf{U}}{\partial t} + \nabla \cdot \mathsf{F}_{U} = \mathsf{S}_{U},
    \label{eq:rhd_conservation_law}
\end{equation}
where
\begin{equation}
\begin{gathered}
    \mathsf{U} =
    \begin{bmatrix}
        \rho \\
        \rho_s \\
        \rho \boldsymbol{v} \\
        E_{\rm gas} \\
        E_\nu \\
        \frac{1}{c^2}\boldsymbol{F}_\nu
    \end{bmatrix},
    \;
    \mathsf{F}_{U} =
    \begin{bmatrix}
        \rho \boldsymbol{v} \\
        \rho_s \boldsymbol{v} \\
        \rho \boldsymbol{v} \otimes \boldsymbol{v} + p\,\mathbb{I} \\
        (E_{\rm gas} + p)\boldsymbol{v} \\
        \boldsymbol{F}_\nu \\
        \mathbb{P}_\nu
    \end{bmatrix},
    \\
    \mathsf{S}_{U} =
    \begin{bmatrix}
        0 \\
        m_s \dot n_s \\
        \int \boldsymbol{G}_\nu \, d\nu \\
        c\int G^{0}_{\nu} \, d\nu + Q_{\rm S} \\
        -c G^{0}_{\nu} + S_\nu \\
        -\boldsymbol{G}_\nu
    \end{bmatrix}\,,
\end{gathered}
\label{eq:rhd_state_flux_source}
\end{equation}
are vectors of the conserved quantities, the advection (flux) terms, and the source terms, respectively. Here $\otimes$ denotes the outer product, $\mathbb{I}$ is the $3\times3$ identity tensor, and the divergence of a tensor is taken over its first index; $\rho$ is the gas density, $\rho_s = m_s n_s$ is the mass density of chemical species $s$ with particle mass $m_s$ and number density $n_s$, $\boldsymbol{v}$ is the gas velocity, $p$ is the gas pressure, $E_{\rm gas}$ is the gas total energy density (thermal plus kinetic, excluding internal chemical energy), $E_\nu$, $\boldsymbol{F}_\nu$, and $\mathbb{P}_\nu$ are the radiation energy density, flux, and pressure tensor per unit frequency at frequency $\nu$, and $c$ is the speed of light.

Terms appearing in $\mathsf{S}_U$ describe both chemical and radiative processes, and are as follows. First, $\dot n_s$ is the net production rate of species $s$ per unit volume. For a reaction $r$ that proceeds at the rate $\mathcal{R}_r$ per unit volume, $\dot n_s$ is given by $\dot n_s = \sum_r \zeta_{s,r}\mathcal{R}_r$, where $\zeta_{s,r}$ is the net stoichiometric coefficient of $s$ in $r$. Second, the quantity $(c\,G^{0}_{\nu}, \boldsymbol{G}_\nu)$ is the radiation four-force density per unit frequency, whose time-like and space-like parts describe the rate at which the matter and radiation field exchange energy and momentum, respectively. The quantity $S_\nu$, which is added to $-cG_\nu^0$ in the radiation source line, is the radiation energy injected per unit volume per unit time per unit frequency by sources that are not modelled as part of the gas, such as stars. We assume that these sources are isotropic, so they add energy but no flux.

Finally, the quantity $Q_{\rm S}$ is the net rate per unit volume at which the gas is heated and cooled by exo- or endothermic chemical reactions. For endothermic reactions we have $Q_{\rm S}=-\sum_s\epsilon_s\dot{n}_s$, where $\epsilon_s$ is the internal chemical energy of one particle of species $s$, measured relative to a reference state (e.g.\ the neutral atoms), but for exothermic reactions the energy released may be partitioned between a portion that goes into gas internal energy (and thus part of $Q_S$) and a portion that goes into radiation (and thus part of $G_\nu^0$). For these reactions we therefore have $Q_{\rm S} + \int Q_\nu \, d\nu =-\sum_s\epsilon_s\dot{n}_s$, where $Q_\nu$ is the chemical reaction-induced radiation emission rate per unit frequency, a term whose treatment we discuss further below. The term $Q_{\rm S}$ can also include heating by chemical reactions that are caused by cosmic rays rather than photons, and cooling by processes that cause photon emission outside the range of frequencies that are explicitly tracked in the simulation (e.g., free-free emission in the radio in a simulation that does not explicitly evolve radiation at radio wavelengths).

\subsection{Frequency discretization}

Written in the lab frame, the radiation four-force density $(c G^{0}_{\nu}, \boldsymbol{G}_\nu)$ is given by \citep{MihalasAndMihalas1984}
\begin{align}
  -c\,G^{0}_{\nu} &\equiv \oint d\Omega\, \left[\eta(\boldsymbol{n},\nu) - \chi(\boldsymbol{n},\nu)\, I(\boldsymbol{n},\nu)\right], \nonumber \\
  -G^{i}_{\nu} &\equiv c^{-1} \oint d\Omega\, n^{i}\left[\eta(\boldsymbol{n},\nu) - \chi(\boldsymbol{n},\nu)\, I(\boldsymbol{n},\nu)\right],
  \label{eq:fourforce_def}
\end{align}
where $I(\boldsymbol{n},\nu)$ is the specific intensity, and $\eta(\boldsymbol{n},\nu)$ and $\chi(\boldsymbol{n},\nu)$ are the matter specific emissivity and absorption coefficient in the lab frame in the direction represented by the unit vector $\boldsymbol{n}$. The integrals run over all directions, $d\Omega$ is the element of solid angle, and superscript $i$ denotes Cartesian components.

In order to solve \autoref{eq:rhd_conservation_law} numerically, we must choose a strategy for evaluating these integrals, and a challenge we face when simulating systems where both photochemical processes and the energy and momentum carried by the radiation continuum are important is that they are most naturally dealt with using different strategies, because the sources of opacity and emission and the nature of the radiation fields are different. Interaction between matter and radiation that is associated with chemical reactions frequently involves line processes where both the matter and the radiation field are far from local thermodynamic equilibrium (LTE), while in systems where radiation forces are significant, which tend to be optically thick and mediated by dust, dominant opacities are continuum rather than line processes, and the matter and radiation come into equilibrium. In a simulation where we wish to capture, for example, both the radiation pressure and photoionization feedback of a massive star, we must be able to treat both regimes.

Fortunately, the two regimes tend to occur in distinct frequency ranges: for ISM applications, chemical reactions tend to be driven by ultraviolet photons, while optically thick radiation that exerts significant forces but does not drive chemistry tends to be found in the infrared part of the spectrum. This makes it natural to separate the four-force vector into separate low- and high-frequency parts,
\begin{equation}
    (c G^{0}_{\nu}, \boldsymbol{G}_\nu) = (c G^{0}_{{\rm lo}, \nu}, \boldsymbol{G}_{{\rm lo},\nu}) + (c G^{0}_{{\rm hi}, \nu}, \boldsymbol{G}_{{\rm hi},\nu}),
\end{equation}
split at some characteristic frequency $\nu_{\rm hi}$, i.e., we take $(c G^{0}_{{\rm lo}, \nu}, \boldsymbol{G}_{{\rm lo},\nu})$ to be non-zero only for $\nu < \nu_{\rm hi}$, and $(c G^{0}_{{\rm hi}, \nu}, \boldsymbol{G}_{{\rm hi},\nu})$ to be non-zero only for $\nu \geq \nu_{\rm hi}$. In practice we generally choose $h\nu_{\rm hi} \approx 5$ eV, low enough in energy that photons in the low-frequency band are to good approximation unimportant for most significant chemical reactions in the ISM, but high enough in energy that dust will sublime long before it is warm enough for its thermal emission to contribute significantly to the high-frequency bands, and so the high-frequency bands are never close to LTE.

\subsubsection{Low-frequency radiation}

For the low-frequency part of the spectrum we assume that continuum opacities dominate, and we adopt the mixed-frame approach whereby we express the emissivity $\eta(\boldsymbol{n},\nu)$ and absorption coefficient $\chi(\boldsymbol{n},\nu)$ by starting with their values $\eta_0(\nu)$ and $\chi_0(\nu)$ in the comoving frame of the gas, where they can be treated as isotropic (i.e.\ independent of $\boldsymbol{n}$), and then expressing their lab-frame counterparts via a Lorentz transformation. This formulation has the major advantage that it allows us to work exclusively in terms of conserved radiation quantities, and to express the equations of RHD in a form that allows conservation of energy and momentum to machine precision -- highly-desirable features, particularly in an adaptive mesh code where the act of refining or de-refining would change the frames in which comoving radiation quantities are defined. However, to ensure accurate calculation of the matter-radiation exchange in systems near LTE, the Lorentz transformation must be carried to at least $O(v/c)$ \citep{Mihalas82a}, and in the dynamic diffusion regime to $O(v^2/c^2)$ \citep{KrumholzEtAl_OVC_2007}; dropping these terms leads to fundamentally incorrect results in optically thick systems. Following \citet{MihalasAndMihalas1984}, we therefore write the continuum part of the four-force density as
\begin{align}
  -c\,G^{0}_{{\rm lo},\nu} &= 4\pi\chi_0(\nu)B_\nu - c\,\chi_0(\nu)E_\nu \nonumber \\
  &\quad + \left(\chi_0(\nu) + \nu\frac{\partial\chi_0}{\partial\nu}\right)\frac{v^i F^i_\nu}{c} + Q_\nu, \label{eq:fourforce_energy_nu} \\
  -G^{i}_{{\rm lo},\nu} &= -\chi_0(\nu)\frac{F^i_\nu}{c} \nonumber \\
  &\quad + \frac{4\pi}{3}\,\frac{v^i}{c^2}\left(2\chi_0(\nu)B_\nu - \nu\frac{\partial\left(\chi_0(\nu)B_\nu\right)}{\partial\nu}\right) \nonumber \\
  &\quad + c^{-1}\left(\chi_0(\nu) + \nu\frac{\partial\chi_0}{\partial\nu}\right)v^j P^{ji}_\nu\,, \label{eq:fourforce_momentum_nu}
\end{align}
where $B_\nu$ is the Planck function evaluated at the matter temperature and $v^i$ is the $i$-th component of the gas velocity.

The $Q_\nu$ term on the right-hand side of \autoref{eq:fourforce_energy_nu} represents a process not included in the original \citeauthor{MihalasAndMihalas1984} mixed-frame formulation: generation of photons in the low-frequency part of the spectrum by chemical processes. For example, recombination of hydrogen produces emission in the optical and infrared part of the spectrum; these photons do not drive further chemical processes (at least in our simple frequency-split approximation), but they must nevertheless be accounted for in order to ensure energy conservation. Similarly, photodissociation of H$_2$ by Lyman-Werner band radiation also produces low-energy emission, since only $\approx 15\%$ of absorptions yield a photodissociation, with the remainder causing the molecule to remain bound and de-excite via fluorescent emission of optical and infrared photons \citep[e.g.,][]{Sternberg88a, Draine96a}. The term $Q_\nu$ represents these rates of chemically-induced emission. There is no corresponding term in the space-like part of the four-vector because we assume that the emission is isotropic in the lab frame, and thus carries no net momentum, consistent with the approach we take below of dropping $O(v/c)$ terms for chemical processes.

\subsubsection{High-frequency radiation}
\label{sec:methods:hifreq}

Since radiation taking part in photochemical reactions is not in LTE, the photochemical absorption and emission terms do not require all the $O(v/c)$ terms, and since the matter-radiation interaction is largely via line processes the mixed frame formulation is inapplicable in any event \citep{MihalasAndMihalas1984}. Therefore, for the high-frequency part of the spectrum we ignore the distinction between lab-frame and comoving-frame opacities. We evaluate the absorption with the lab-frame radiation energy density, and keep only the $O(v/c)$ term for the work done by the radiation force on the gas. We drop the other $O(v/c)$ terms, an approximation that is acceptable as long as the system never approaches LTE.

We also omit thermal emission by dust from the high-frequency part of the spectrum. Dust sublimes at $T_{\rm sub} \sim 2000$~K, so $k_B T_d \lesssim 0.2$~eV $\ll h\nu_{\rm hi}$ and $B_\nu(T_d)$ is exponentially small at $\nu \geq \nu_{\rm hi}$. Dust therefore absorbs radiation in both the low- and high-frequency parts of the spectrum, but its thermal emission goes entirely into the low-frequency part.

With these approximations, each photoreaction $r$ absorbs one photon and thus gives a photon destruction rate per unit volume
\begin{equation}
  \mathcal{R}_r = \int_0^\infty c\,\sigma_r(\nu)\,n_{s_r}\,\frac{E_\nu}{h\nu}\,d\nu,
  \label{eq:photoreaction_rate}
\end{equation}
where $n_{s_r}$ is the number density of the absorbing species $s_r$, $h$ is the Planck constant, and $\sigma_r(\nu)$ is the cross-section of reaction $r$ in the comoving frame. The absorption coefficient of the photochemical part is therefore
\begin{equation}
  \chi_{\rm hi}(\nu) = \sum_r \sigma_r(\nu)\,n_{s_r} + \chi_0(\nu)
  \label{eq:chi_pc}
\end{equation}
where the sum runs over all photoreactions, and $\chi_0(\nu)$ is the continuum opacity at frequency $\nu$. Per our split at frequency $\nu_{\rm hi}$, we assume that $\sigma_r(\nu)$ can be approximated as zero for $\nu < \nu_{\rm hi}$. Therefore the high-frequency part of the four-force density is
\begin{align}
  -c\,G^{0}_{{\rm hi},\nu} &= - c\,\chi_{\rm hi}(\nu)\,E_\nu - \chi_{\rm hi}(\nu)\,\frac{v^i F^i_\nu}{c} + Q_\nu, \label{eq:fourforce_pc_energy} \\
  -G^{i}_{{\rm hi},\nu} &= -\chi_{\rm hi}(\nu)\,\frac{F^i_\nu}{c}. \label{eq:fourforce_pc_momentum}
\end{align}
The term $Q_\nu$ here has the same meaning as for the low-frequency part of the spectrum: it is the rate of chemically-induced emission, which can occur in the high-frequency part of the spectrum as well as the low-frequency one (e.g., via recombination of hydrogen directly to the ground state, which produces a photon with enough energy to cause another ionization).


\subsubsection{Discretization into frequency groups}

Following the approach in \citet{HeEtAl2024_RHD}, we discretize the system in frequency by breaking the spectrum into groups with edges $[\nu_{g-}, \nu_{g+}]$ for $g = 1, 2, \ldots N_g$, with $\nu_{g+} = \nu_{g+1,-}$; we require that $\nu_{\rm hi}$ be exactly equal to one of the bin edge frequencies, so that each frequency group falls entirely into the low-frequency or high-frequency parts of the spectrum that we have defined, and we use the low-frequency approximation for $g \leq N_{g,\rm lo}$ and the high-frequency approximation for $g > N_{g,\rm lo}$. Integrating \autoref{eq:rhd_conservation_law} over each of these groups gives us the frequency-discretized state vector, flux vector, and source vector
\begin{equation}
\begin{gathered}
    \mathsf{U} =
    \begin{bmatrix}
        \rho \\
        \rho_s \\
        \rho \boldsymbol{v} \\
        E_{\rm gas} \\
        E_g \\
        \frac{1}{c^2}\boldsymbol{F}_g
    \end{bmatrix},
    \;
    \mathsf{F}_{U} =
    \begin{bmatrix}
        \rho \boldsymbol{v} \\
        \rho_s \boldsymbol{v} \\
        \rho \boldsymbol{v} \otimes \boldsymbol{v} + p\,\mathbb{I} \\
        (E_{\rm gas} + p)\boldsymbol{v} \\
        \boldsymbol{F}_g \\
        \mathbb{P}_g
    \end{bmatrix},
    \\
    \mathsf{S}_{U} =
    \begin{bmatrix}
        0 \\
        m_s \dot n_s \\
        \sum_{g=1}^{N_g} \boldsymbol{G}_g \\
        c\sum_{g=1}^{N_g} G^{0}_{g} + Q_{\rm S} \\
        -c G^{0}_{g} + S_g \\
        -\boldsymbol{G}_g
    \end{bmatrix}\,,
\end{gathered}
\label{eq:rhd_state_flux_source_discretized}
\end{equation}
where for any frequency-dependent quantity $q_\nu$ we define $q_g = \int_{\nu_{g-}}^{\nu_{g+}} q_\nu \, d\nu$.

The discretized four-vector $(cG^0_g, \boldsymbol{G}_g)$ is different for the low- and high-frequency groups, corresponding to the different approximations we have made for them. For the low-frequency groups our frequency-dependent expressions, \autoref{eq:fourforce_energy_nu} and \autoref{eq:fourforce_momentum_nu}, are identical to the ones used in \citet{HeEtAl2024_RHD} with the exception of the added $Q_\nu$ chemical source term, and evaluation of the integrals therefore gives the same results (their equations 21 and 22), which for completeness we quote here. For \citeauthor{HeEtAl2024_RHD}'s recommended frequency-averaging scheme whereby we approximate the frequency-dependent opacity $\chi_0(\nu)$ within each group with a powerlaw form $\chi_0(\nu) = \chi_0(\nu_{g-}) (\nu/\nu_{g-})^{\alpha_{\chi0,g}}$ and we approximate the spectral shape of the radiation energy density \textit{within} a single band as carrying equal energy per unit log frequency, we have
\begin{align}
    -c G_g^0 & = 4\pi \chi_{0E,g} B_g - c \chi_{0E,g} E_g
    \nonumber \\
    & {} + (1 + \alpha_{\chi0,g}) \chi_{0F,g} \frac{v^i}{c} F_g^i + Q_g
    \label{eq:cG0_he24}
    \\
    -G_g^i & = -\frac{1}{c} \chi_{0F,g} F_g^i + 4\pi \frac{v_i}{c^2} \left[\chi_{0E,g} B_g - \frac{1}{3}\Delta_g(\nu\chi_0 B_\nu)\right]
    \nonumber  \\
    & {} + \left(1 + \alpha_{\chi0,g}\right) \chi_{0E,g} \frac{v_j}{c} P_g^{ji},
\end{align}
where the group-averaged comoving-frame energy- and flux-mean opacities are
\begin{align}
    \chi_{0E,g} & = \frac{\chi_0(\nu_{g-})}{\ln r_g}
    \begin{cases}
        \left(\frac{r_g^{\alpha_{\chi0,g}} - 1}{\alpha_{\chi0,g}}\right), & \alpha_{\chi0,g} \neq 0 \\
        \ln r_g, & \alpha_{\chi0,g} = 0
    \end{cases} \\
    \chi_{0F,g} & = \frac{\frac{4}{3}\chi_{0E,g} B_g + \frac{1}{3}\left[\alpha_{\chi0,g}\chi_{0E,g} B_g - \Delta_g(\nu\chi_0 B_\nu)\right]}{\frac{4}{3} B_g - \frac{1}{3}\Delta_g(\nu B_\nu)},
\end{align}
and we have defined $r_g\equiv \nu_{g+}/\nu_{g-}$ and $\Delta_g(q_\nu) \equiv q_{\nu_{g+}} - q_{\nu_{g-}}$ for any frequency-dependent quantity $q_\nu$. The extra quantity $Q_g$ appearing on the right-hand side of \autoref{eq:cG0_he24} is simply the chemical photon production rate $Q_\nu$ integrated over the group frequency range. An important point for our purposes is that, as shown by \citeauthor{HeEtAl2024_RHD}, the particular functional forms given above for the frequency-averaged opacities are \textit{required} in order to ensure that the discrete equations properly approach the diffusion limit and thus give the correct radiation flux and radiation pressure force at high optical depth, which is why we enforce these choices for the low-frequency part of the spectrum.

For the high-frequency groups, by contrast, the key requirement is photon conservation, and we therefore choose to adopt a fixed mean photon energy $\langle h\nu\rangle_g$ for each group, so that we may regard $E_g/\langle h \nu\rangle_g$ as the number density of photons in the group. For the same assumed within-band spectral shape of flat energy per log frequency we adopt for low-energy groups, we have
\begin{equation}
    \langle h\nu\rangle_g = h\nu_{g-} \ln r_g \frac{r_g}{r_g-1},
    \label{eq:mean_photon_energy}
\end{equation}
but we allow different choices of energy weighting as well. Given this choice, we can then write the four-force density for the high-frequency groups as
\begin{align}
    c\,G^{0}_{g} &= c\,\chi_{0E,g}\,E_g + \sum_{r}\langle h\nu\rangle_g\,\mathcal{R}_{r,g}
    \nonumber \\
    & {} + \left(\sum_r \sigma_{r,g} n_{s_r} + \chi_{0E,g}\right)\frac{\boldsymbol{v}\cdot\boldsymbol{F}_g}{c} - Q_g \nonumber \\
    &\equiv c\,\alpha_g\,E_g + \alpha_g\,\frac{\boldsymbol{v}\cdot\boldsymbol{F}_g}{c} - Q_g, \label{eq:chemical_group_fourforce} \\
    \boldsymbol{G}_g &= \alpha_g\,\frac{\boldsymbol{F}_g}{c}, \label{eq:chemical_group_fourforce_mom}
\end{align}
where we have, for convenience, defined $\alpha_g = \sum_r \sigma_{r,g} n_{s_r} + \chi_{0E,g}$ as the total chemical plus dust continuum absorption coefficient for the group, and we have defined the band-averaged reaction rate for reaction $r$ over frequency group $g$ as
\begin{equation}
    \mathcal{R}_{r,g} = c\,\sigma_{r,g}\,n_{s_r}\,\frac{E_g}{\langle h\nu\rangle_g},
    \label{eq:photoreaction_rate_group}
\end{equation}
with
\begin{equation}
    \sigma_{r,g} = \frac{\int_{\nu_{g-}}^{\nu_{g+}} \sigma_{r}(\nu) \nu^{-2}\, d\nu}{\int_{\nu_{g-}}^{\nu_{g+}} \nu^{-2}\, d\nu}
    \label{eq:mean_cross_section}
\end{equation}
the group-averaged cross-section for that reaction, again assuming flat energy per logarithmic frequency interval; however, the powerlaw index of $dE/d\ln \nu$ within a band is user-selectable, and different choices than zero will change the index. Actual computation of the band-averaged cross-sections and rates is handled by the \textsc{JAFF} photochemistry package \citep{SarkarEtAl2027}.

\subsubsection{Closure}

Our discretization completes the specification of all the terms in the discretized version of \autoref{eq:rhd_conservation_law} except the radiation pressure tensor $\mathbb{P}_g$. To supply this term we adopt the M1 closure relation \citep{Levermore1984}, which relates the radiation pressure tensor to the radiation energy density and flux as
\begin{equation}
    \mathbb{P}_g = \frac{1-\xi_g}{2}E_g\,\mathbb{I} + \frac{3\xi_g-1}{2}\hat{\boldsymbol{n}}_g\otimes\hat{\boldsymbol{n}}_g E_g,
    \label{eq:m1_pressure_tensor}
\end{equation}
where $\xi_g$ is the Eddington factor for group $g$, given by
\begin{equation}
    \xi_g = \frac{3 + 4f_g^2}{5 + 2\sqrt{4 - 3f_g^2}},
    \label{eq:m1_eddington_factor}
\end{equation}
where $f_g=|\boldsymbol{F}_g|/(cE_g)$ is the reduced flux, and $\hat{\boldsymbol{n}}_g = \boldsymbol{F}_g/|\boldsymbol{F}_g|$ is the unit vector in the direction of the radiation flux. Following \citet{HeEtAl2024_RHD}, this closure is applied group-by-group, so different radiation groups can have different Eddington factors.

\subsection{Partial dust-gas coupling}

Thus far in writing down the equations, we have implicitly assumed that there is a single matter temperature $T$ at which the Planck function is to be evaluated. However, the continuum emission that the Planck term describes comes from dust grains, which in low-density material may be at a different temperature from the gas. It is therefore important to extend our formalism to the gas where thermal coupling between the dust and gas is imperfect, and the dust temperature $T_d$ is not identical to the gas temperature $T$.

Our basic assumption for handling this case is that the dust has negligible heat capacity, and its temperature must therefore always be in instantaneous balance between absorption of radiation, emission of radiation, and collisional exchange with the gas. Quantitatively, the rate at which the dust absorbs energy from the radiation field is $\sum_g c \chi_{0E,g} E_g$, summed over all groups, and the rate at which it emits energy is $\sum_g 4\pi \chi_{0E,g} B_g(T_d)$, summed over the low-frequency groups only (\autoref{sec:methods:hifreq}). The dust temperature is then set implicitly by the condition
\begin{equation}
    0 = \sum_{g=1}^{N_g} c \chi_{0E,g} E_g - \sum_{g=1}^{N_{g,\rm lo}} 4\pi \chi_{0E,g} B_g(T_d) + \Psi_{\rm gd}(T, T_d),
    \label{eq:dust_temp}
\end{equation}
where $\Psi_{\rm gd}(T, T_d)$ is the rate at which collisions transfer energy from the gas to the dust, which is proportional to $T - T_d$. At high densities the coefficient of this proportionality is large and so the solution is forced to $T_d = T$, while at low densities $\Psi_{\rm gd}$ is negligible and the dust temperature is set by the balance between radiation emission and absorption alone.

In the case where dust and gas are imperfectly coupled, we must also modify the source term in the gas energy equation, changing it to
\begin{equation}
    \mathsf{S}_{U} =
    \begin{bmatrix}
        0 \\
        m_s \dot n_s \\
        \sum_{g=1}^{N_g} \boldsymbol{G}_g \\
        c\sum_{g=1}^{N_g} G'^0_{g} - \Psi_{\rm gd} + Q_{\rm S} \\
        -c G^{0}_{g} + S_g \\
        -\boldsymbol{G}_g
    \end{bmatrix}
    \label{eq:SU_dust}
\end{equation}
where the Planck functions that appear in the radiation four-force $(cG_g^0, \boldsymbol{G}_g)$ are evaluated at the dust temperature $T_d$, and we have defined
\begin{equation}
    -cG'^0_g = Q_g +
    \begin{cases}
        (1 + \alpha_{\chi0,g}) \chi_{0F,g} \frac{v_i}{c} F_g^i, & g \leq N_{g,\rm lo} \\
        -\sum_r \langle h\nu\rangle_g \mathcal{R}_{r,g} - \alpha_g \frac{v_i}{c} F^i_g, & g > N_{g,\rm lo}
    \end{cases}
    \label{eq:G0prime}
\end{equation}
The quantity $-cG'^0_g$ represents the energy transferred from the radiation field to the gas directly, removing the part that is mediated by dust. By combining this expression for $cG'^0_g$ with the expressions for $cG^0_g$ given by \autoref{eq:cG0_he24} and \autoref{eq:chemical_group_fourforce} for the low- and high-frequency groups, respectively, and making use of \autoref{eq:dust_temp}, one can readily verify that the sum of the gas and radiation energy source terms in this modified $\mathsf{S}_U$ remains identically zero, i.e.,
\begin{equation}
    c\sum_{g=1}^{N_g} G'^0_{g} - \Psi_{\rm gd} - \sum_{g=1}^{N_g} c G^{0}_{g} = 0.
\end{equation}
Thus this version of the source term remains exactly energy-conserving. It is also manifestly the case that, in the limit $T_d \to T$, i.e., where the dust and gas temperatures are the same, the source term of \autoref{eq:SU_dust} reduces to the one given by \autoref{eq:rhd_state_flux_source_discretized}.

\subsection{Reduced speed of light approximation} \label{sec:methods:rsla}

Explicit integration of \autoref{eq:rhd_conservation_law} is generally prohibitively expensive for non-relativistic systems, because the transport speed $c$ in the radiation energy and flux rows of $\mathsf{F}_U$ leads to a severe time step constraint. For this reason, many explicit RHD codes, including \quokka, incorporate a reduced speed of light approximation to keep the radiation timesteps affordable. In this section, we describe our flavor of the reduced speed of light approximation (RSLA), which is optimized for systems where the radiation field quickly attains equilibrium, or equivalently, where the speed of light is effectively infinite (see \citealt{Gnedin2026PhotonConsRSLA} for a discussion). The RSLA has two parts: a reduction in the radiation transport speed from $c$ to $\hat{c}$ in $\mathsf{F}_U$ and -- potentially -- a corresponding change to the radiation source terms in $\mathsf{S}_U$.

For radiation transport our RSLA is the same for the low- and high-frequency groups, and follows the strategy of \citet{HeEtAl2024_IMEX}. However, we make different choices for our treatment of the source terms for the low- and high-frequency groups, driven by our different accuracy goals for these two regimes. For the low-frequency groups, we follow \citet{HeEtAl2024_IMEX} in applying the reduction factor $\hat{c}/c$ to the source terms as well as the transport ones, while by contrast for our high-frequency groups we apply the factor $\chat/c$ to all terms \textit{except} the stellar and chemical sources. Correspondingly, in the gas energy and chemical source terms we multiply the source terms for high-frequency groups by $\chat/c$, while leaving those for the low-frequency groups unchanged. In terms of our state, flux, and source vectors, the form of the RSLA we adopt is
\begin{equation}
\begin{gathered}
    \mathsf{U} =
    \begin{bmatrix}
        \rho \\
        \rho_s \\
        \rho \boldsymbol{v} \\
        E_{\rm gas} \\
        E_g \\
        \frac{1}{c\chat}\boldsymbol{F}_g
    \end{bmatrix},
    \;
    \mathsf{F}_{U} =
    \begin{bmatrix}
        \rho \boldsymbol{v} \\
        \rho_s \boldsymbol{v} \\
        \rho \boldsymbol{v} \otimes \boldsymbol{v} + p\,\mathbb{I} \\
        (E_{\rm gas} + p)\boldsymbol{v} \\
        \frac{\chat}{c}\boldsymbol{F}_g \\
        \mathbb{P}_g
    \end{bmatrix},
    \\
    \mathsf{S}_{U} =
    \begin{bmatrix}
        0 \\
        m_s \dot n_s \\
        \sum_{g=1}^{N_{g,\rm lo}} \boldsymbol{G}_g + \sum_{g=N_{g,\rm lo}+1}^{N_g} \frac{\chat}{c} \boldsymbol{G}_g\\
        c\sum_{g=1}^{N_{g,\rm lo}} G^{0}_{g} + \chat\sum_{g=N_{g,\rm lo}+1}^{N_g} G^{0}_{g} + Q_{\rm S} \\
        \begin{cases}
            -\chat G^{0}_{g} + (\chat/c)S_g, & g \leq N_{g,\rm lo} \\
            -\frac{\chat}{c}(c G^0_g + Q_g) + Q_g + S_g, & g > N_{g,\rm lo}
        \end{cases} \\
        -\boldsymbol{G}_g
    \end{bmatrix}\,,
\end{gathered}
\label{eq:rhd_state_flux_source_discretized_rsla}
\end{equation}
and the chemical reaction rates that enter the gas source terms $\dot{n}_s$ and $Q_S$ are modified to
\begin{equation}
  \mathcal{R}_r = \chat\,\sigma_r\,n_{s_r}\,\frac{{E}_g}{\langle h\nu\rangle_g},
  \label{eq:rsla_photoreaction_rate}
\end{equation}
i.e., the leading coefficient is changed from $c$ to $\chat$. Equivalently, the individual equations for radiation energy and flux read
\begin{align}
  \frac{\partial E_g}{\partial t} + \frac{\chat}{c}\nabla\cdot\boldsymbol{F}_g &= \frac{\chat}{c}\left(-c\,G^{0}_{g} + S_g\right), \label{eq:rsla_thermal_erad} \\
  \frac{1}{c\,\chat}\frac{\partial \boldsymbol{F}_g}{\partial t} + \nabla\cdot \mathbb{P}_g &= -\boldsymbol{G}_g. \label{eq:rsla_thermal_frad}
\end{align}
for the low-frequency groups, and
\begin{align}
  \frac{\partial {E}_g}{\partial t} + \frac{\chat}{c}\nabla\cdot{\boldsymbol{F}}_g &= -\chat\,\alpha_g {E}_g
  \nonumber \\
  & {} - \frac{\chat}{c}\,\alpha_g\,\frac{\boldsymbol{v}\cdot{\boldsymbol{F}}_g}{c} + Q_g + S_g, \label{eq:rsla_chemical_erad} \\
  \frac{1}{c\,\chat}\frac{\partial {\boldsymbol{F}}_g}{\partial t} + \nabla\cdot{\mathbb{P}}_g &= -\alpha_g\,\frac{{\boldsymbol{F}}_g}{c}.\label{eq:rsla_chemical_frad}
\end{align}
for the high-frequency ones. In the case of partial dust-gas coupling, the radiation energy and flux terms are the same as in \autoref{eq:rhd_state_flux_source_discretized_rsla}, the change to the gas energy source term is completely analogous (i.e., $c\sum_{g=1}^{N_g} G'^0_g$ is replaced by $c\sum_{g=1}^{N_{g,\rm lo}} G'^0_g + \chat \sum_{g=N_{g,\rm lo}+1}^{N_g} G'^0_g$ in \autoref{eq:SU_dust}), and the equation for the dust temperature becomes (c.f.~\autoref{eq:dust_temp})
\begin{align}
    0 & = c \sum_{g=1}^{N_{g,\rm lo}}\chi_{0E,g} E_g + \chat \sum_{g=N_{g,\rm lo}+1}^{N_g}\chi_{0E,g} E_g
    \nonumber \\
    & - 4\pi \sum_{g=1}^{N_{g,\rm lo}}\chi_{0E,g} B_g(T_d) +
    \Psi_{\rm gd}(T, T_d),
    \label{eq:dust_temp_rsla}
\end{align}

To understand the motivation for our different treatments of the low- and high-frequency groups, it is helpful to consider the steady-state solutions toward which each of these treatments will converge. In steady-state the time derivatives vanish, and this means that all the factors of $\hat{c}/c$ cancel from \autoref{eq:rsla_thermal_erad} and \autoref{eq:rsla_thermal_frad}. Consequently, the steady-state solution with the RSLA is the same as it would be with $\hat{c} = c$, meaning that the stored radiation field is physical, and the rate at which these fields transfer energy and momentum to the gas are unaffected by the RSLA. This is the correct choice for the low-frequency groups because these groups dominate the radiation pressure force, and thus it is critical that our solution approach the correct steady-state in order to ensure that the correct radiation force is applied to the matter.

Applied to chemistry, however, the approach we use for the low-frequency groups would violate photon conservation, as pointed out by \citet{Gnedin2026PhotonConsRSLA}. By contrast, the flavor of RSLA we use for the high-frequency groups is designed to avoid this problem. To see this, note that \autoref{eq:rsla_chemical_frad} also contains no $\chat$ once its time derivative is dropped, but \autoref{eq:rsla_chemical_erad} does -- in steady-state it becomes
\begin{equation}
    \nabla\cdot{\boldsymbol{F}}_g + \alpha_g c {E}_g + \alpha_g\,\frac{\boldsymbol{v}\cdot{\boldsymbol{F}}_g}{c} = \frac{c}{\chat}\left(Q_g + S_g\right). \label{eq:rsla_chemical_steady}
\end{equation}
This is equivalent to the physical steady-state equation with the chemical and stellar source terms rescaled by $c/\chat$. Since these are the only sources of high-frequency radiation, this means that the stored radiation field is amplified by a factor of $c/\chat$ compared to its true physical value; for example in the case of hydrogen ionization, every ionizing photon produced by a star or by a recombination adds $c/\chat$ photons to the radiation field. However, the photoreaction rate experienced by the gas in \autoref{eq:rsla_photoreaction_rate} has a $\chat$ in place of $c$, and is therefore decreased by the same factor -- every ionization of a hydrogen atom removes $c/\chat$ photons from the radiation field. The net effect is that the actual photoreaction rate produced by a given stellar or chemical source is correct, as is the energy deposited into the gas by photoreactions. Consequently, photon conservation -- our primary goal for the high frequency groups -- is maintained, and the code produces the correct number of particles of each species, puts ionization and dissociation fronts at their correct locations, and gives the correct temperature in gas whose temperature is controlled primarily by chemical heating.

The two forms of the RSLA also assign different energies to the stored radiation. From the gas energy row of \autoref{eq:rhd_state_flux_source_discretized_rsla}, absorbing an energy $\Delta E$ from a low-frequency group delivers $(c/\chat)\,\Delta E$ to the gas, whereas absorbing $\Delta E$ from a high-frequency group delivers exactly $\Delta E$. In our formulation the two sets of groups exchange energy only through matter, and only from high to low frequency: dust absorbs high-frequency radiation and re-emits it in the low-frequency groups, and chemical reactions emit into the low-frequency groups. Both channels enter the low-frequency groups with the factor $\chat/c$ (\autoref{eq:dust_Eg} and \autoref{eq:dust_balance}), so neither creates nor destroys energy.

We caution that, while our choices give the correct quasi-steady state behavior, they are not exact outside a quasi-steady state. In particular, photons that have been emitted in the high-frequency bands but not yet absorbed are held in the stored field, and this reservoir is larger than the physical one by a factor of $c/\chat$. However, this behavior is a general feature of the RSLA, and is not unique to our flavor of it.

\subsection{Implementation in \quokka}

Having written down the discretized equations we seek to solve, we now describe our numerical method for solving them.

\subsubsection{Overview of \quokka}
\label{sec:methods:quokka}

\autoref{eq:rhd_conservation_law} is a stiff system of partial differential equations involving multiscale physics. Its different terms therefore require different numerical methods. Broadly speaking, the physical phenomena covered by \autoref{eq:rhd_conservation_law} are hyperbolic transport of radiation and matter, radiation--matter energy and momentum exchange via continuum processes, radiation--matter energy and momentum exchange via photochemical processes involving atomic or molecular transitions, and matter--matter exchange via chemical reactions. We compute all these processes in \quokka \citep{WibkingKrumholz2022}, a two-moment RHD code built on the \textsc{AMReX} block-structured adaptive mesh refinement (AMR) framework \citep{ZhangEtAl2019}, targeting both CPU and GPU architectures with a single C++20 codebase.

\begin{figure*}
    \centering
    \includegraphics[width=\textwidth]{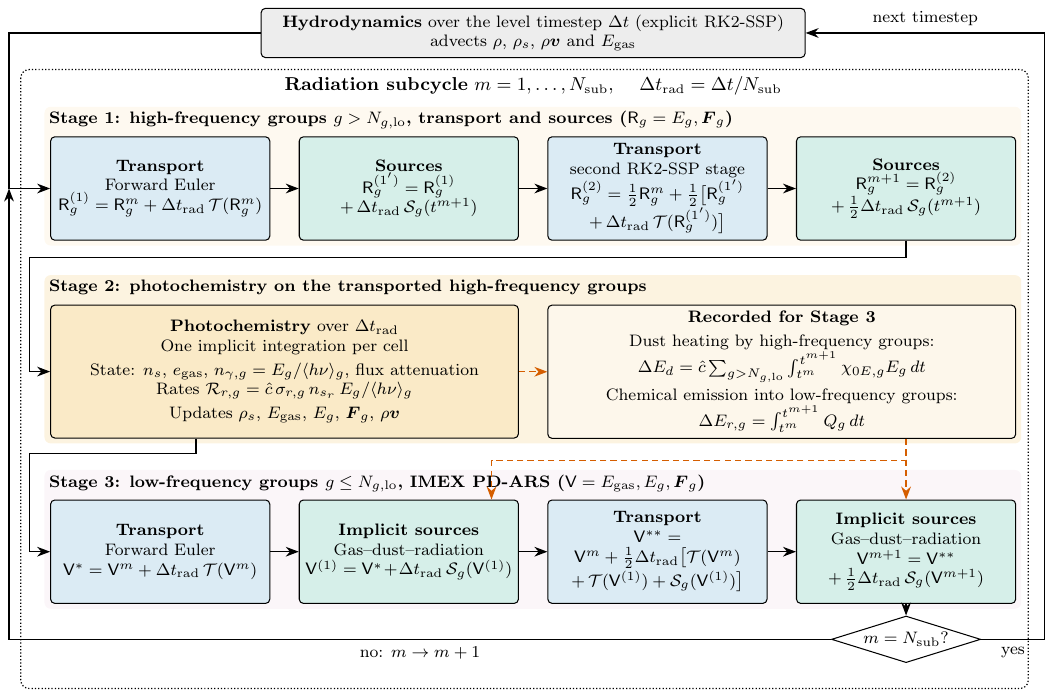}
    \caption{Flow of one timestep on an AMR level. The hydrodynamic update is followed by $N_{\rm sub}$ radiation subcycles. Each subcycle has three steps. First, the high-frequency groups are transported with RK2-SSP and their sources are added after each of the stages (top row). Second, one implicit solve per cell updates the species, the gas energy and the high-frequency groups due to photochemistry (middle row). Third, the low-frequency groups and the gas are advanced with the IMEX PD-ARS scheme (bottom row). Blue boxes are explicit transport and green boxes are source or implicit steps. The dashed arrows show the dust heating and the chemical emission terms from the photochemistry step, which act as source terms during the low-frequency stage.\\}
    \label{fig:flowchart}
\end{figure*}

For the hyperbolic transport terms, \quokka already offers a robust hydrodynamics solver with piecewise-parabolic reconstruction and an HLLC Riemann solver, and a two-moment radiation solver with the M1 closure relation and the HLL Riemann solver; we use these solvers unmodified for the hydrodynamics and radiation transport parts of our implementation. (\quokka~also includes magnetohydrodynamics, \citealt{Kriel26b}, but we do not use the MHD module in any of the tests presented here.) The radiation timestep is set by a Courant condition on the reduced speed of light, $\Delta t_{\rm rad} \propto \Delta x_{\rm min}/\chat$, where $\Delta x_{\rm min}$ is the smallest cell size. Updates are operator split between hydrodynamics and radiation, and the radiation is sub-cycled -- each hydrodynamic update of length $\Delta t$ is followed by $N_{\rm sub}$ radiation subcycles, each of length $\Delta t_{\rm rad} = \Delta t/N_{\rm sub}$. We next describe the steps we carry out within each radiation subcycle, and we summarize all the stages involved in a single time step in \autoref{fig:flowchart}.


\subsubsection{Time integration strategy for radiation sub-cycles} \label{sec:methods:core_architecture}

The differences in our physical treatment of the low- and high-frequency parts of the spectrum must also be reflected in our algorithmic choices. The low-frequency part must be accurate in every regime, from free streaming to the dynamic diffusion limit, and must limit to the correct behavior at high optical depth. The asymptotic-preserving implicit-explicit (IMEX) time-integration scheme introduced by \citet{HeEtAl2024_IMEX}, which is based on the PD-ARS integrator of \citet{ChuEtAl2019}, is designed to guarantee this, and for this reason we must continue to use it for the low-frequency groups. For photochemical processes, the key requirement for many applications is photon conservation. Photochemistry could be made part of the same IMEX integration scheme we use for the low-frequency groups, but because the photochemical update involves integration of a potentially-complex chemical network this would be costly, since it requires two implicit solves per cycle; it would also bring no benefit, since in writing out the equations governing photochemistry we have dropped some of the relativistic correction terms that would be required to guarantee exact recovery of the diffusion limit at high optical depth. It is therefore preferable to integrate photochemical processes with a photon-conserving method that involves only a single implicit integration per radiation sub-cycle, so we split our numerical treatment of radiation groups in the same way that we split our physical approximations.

A radiation subcycle starts with the transport of high-frequency radiation groups (Stage 1 in \autoref{fig:flowchart}). This is done in two stages using the explicit RK2-SSP scheme described in \citet{HeEtAl2024_IMEX}. Sources for these groups, such as stars, are added after each transport stage. Formally, let ${\mathsf{R}}_g = ({E}_g, {\boldsymbol{F}}_g)$ be the stored radiation state of high-frequency group $g$, let $\mathcal{T}$ be the transport operator (corresponding to the $\nabla\cdot \mathsf{F}_U$ part of the final two lines of \autoref{eq:rhd_conservation_law}), and $\mathcal{S}_g$ be the source of group $g$ evaluated at the end of the subcycle. Superscript $m$ denotes the start of the subcycle. The first stage transports the radiation field with a forward Euler step,
\begin{equation}
    {\mathsf{R}}_g^{(1)} = {\mathsf{R}}_g^{m} + \Delta t_{\rm rad}\,\mathcal{T}\left({\mathsf{R}}_g^{m}\right),
\end{equation}
with the transport computed using \quokka's HLL Riemann solver as described in \citet{WibkingKrumholz2022}. We then add the sources over a full subcycle,
\begin{equation}
    {\mathsf{R}}_g^{(1')} = {\mathsf{R}}_g^{(1)} + \Delta t_{\rm rad}\,\mathcal{S}_g(t^{m+1}).
\end{equation}
The second stage transports the radiation field with the second RK2-SSP stage,
\begin{equation}
    {\mathsf{R}}_g^{(2)} = \tfrac{1}{2}{\mathsf{R}}_g^{m} + \tfrac{1}{2}\left[{\mathsf{R}}_g^{(1')} + \Delta t_{\rm rad}\,\mathcal{T}\left({\mathsf{R}}_g^{(1')}\right)\right].
\end{equation}
We then add the sources over half a subcycle,
\begin{equation}
    {\mathsf{R}}_g^{m+1} = {\mathsf{R}}_g^{(2)} +\tfrac{1}{2}\Delta t_{\rm rad}\,\mathcal{S}_g(t^{m+1}).
\end{equation}

The transport stage is followed by photochemistry (Stage 2 in \autoref{fig:flowchart}), which is described in detail in \autoref{sec:methods:photochemistry}. Briefly, photochemistry is solved with a photon-conserving implicit integrator that simultaneously updates the photon number densities and fluxes in the high-frequency radiation groups, the species densities, and the gas energy. It also records both the total amount of energy deposited into dust in each cell by the high-frequency groups
\begin{equation}
    \Delta E_{d} \equiv \chat \sum_{g=N_{g,\rm lo}+1}^{N_g} \int_{t^m}^{t^{m+1}}\chi_{0E,g} E_g\, dt,
\end{equation}
and the energy deposited into the low-frequency groups by chemical reactions,
\begin{equation}
    \Delta E_{r,g}\equiv \int_{t^m}^{t^{m+1}} Q_g \, dt.
\end{equation}
Both of these are needed in the next stage.

The update for the low-frequency groups (Stage 3 in \autoref{fig:flowchart}) is next, and follows the procedure described in detail in \citet{HeEtAl2024_IMEX}. It can be summarized as follows. Let $\mathsf{V} = (E_{\rm gas}, E_g, \boldsymbol{F}_g)$ be the vector of the gas energy and the low-frequency radiation groups, and let $\mathcal{T}$ and $\mathcal{S}_g$ again be the transport and source operators; $\mathcal{T}$ is the same as for the high-frequency groups, while $\mathcal{S}_g$ is different reflecting the different source terms in $\mathsf{S}_U$ for the low- and high-frequency groups.
The PD-ARS scheme advances $\mathsf{V}$ in two stages,
\begin{align}
    \mathsf{V}^{(1)} &= \mathsf{V}^{m} + \Delta t_{\rm rad}\,\mathcal{T}\left(\mathsf{V}^{m}\right) + \Delta t_{\rm rad}\,\mathcal{S}_g\left(\mathsf{V}^{(1)}\right), \label{eq:thermal_stage1} \\
    \mathsf{V}^{m+1} &= \mathsf{V}^{m} + \tfrac{1}{2}\Delta t_{\rm rad}\left[\mathcal{T}\left(\mathsf{V}^{m}\right) + \mathcal{T}\left(\mathsf{V}^{(1)}\right)\right] \nonumber \\
    &\quad + \tfrac{1}{2}\Delta t_{\rm rad}\left[\mathcal{S}_g\left(\mathsf{V}^{(1)}\right) + \mathcal{S}_g\left(\mathsf{V}^{m+1}\right)\right]. \label{eq:thermal_stage2}
\end{align}
The transport is treated explicitly and the source terms implicitly. The two-stage IMEX process ensures that we correctly recover the diffusion limit at high optical depth, something that an RK2-SSP or similar update with unmatched explicit and implicit stages does not provide. We solve the implicit equations for the source terms $\mathcal{S}_g$ using the procedure described in \autoref{sec:methods:dust}. This solution requires the rates of dust heating by radiation in the high-frequency groups and the rates of chemically-induced photon emission, since these both appear in $\mathsf{S}_U$. We take these to be the average rates over the time step of the values computed during Stage 2, i.e., in \autoref{eq:G0prime} and \autoref{eq:dust_temp_rsla} we adopt
\begin{align}
    Q_g & = \frac{\Delta E_{r,g}}{\Delta t_{\rm rad}} \\
    \chat \sum_{g=N_{g,\rm lo}+1}^{N_g} \chi_{0E,g} E_g & = \frac{\Delta E_{d}}{\Delta t_{\rm rad}}.
\end{align}
This completes one radiation sub-cycle.

\subsubsection{Photochemistry solver} \label{sec:methods:photochemistry}

We integrate photochemistry with a stiff ordinary differential equation (ODE) solver that runs independently in each cell, and entirely on GPU, with no exchange of data to the CPU. The infrastructure is loosely inspired by the non-equilibrium chemical-kinetics infrastructure of the \microphysics\ codebase \citep{AMReXAstroMicrophysics2026}. Our goal is to conserve photons in the high-frequency groups, and we therefore update these groups in terms of their photon number densities rather than their energy densities.

The integrator acts on a state vector
\begin{equation}
    \mathbf{y} = \big( \{n_s\},\; e_{\rm gas},\; \{n_{\gamma,g},\, \boldsymbol{f}_g\},\; \{\Delta E_{r,g}\},\; \Delta E_{\rm d} \big),
\end{equation}
which contains the number density of each chemical species $n_s$, the gas internal energy $e_{\rm gas}$, the photon number densities $n_{\gamma,g} = E_g/\langle h\nu\rangle_g$ and reduced fluxes $\boldsymbol{f}_g = \boldsymbol{F}_g/E_g$ of each high-frequency group, and the energies $\Delta E_{r,g}$ and $\Delta E_d$ deposited in each low-frequency group and in the dust, respectively.

The evolution of this state vector is described by a right-hand side (RHS) function $\dot{\mathbf{y}}(\mathbf{y})$, which is determined by the set of chemical reactions included in the problem. The RHS function and its Jacobian, which our ODE solver requires, can be written by hand or generated by the \jaff~chemical network generator \citep{SarkarEtAl2027}.


We implement four solvers, all drawn from the Rosenbrock family \citep{Rosenbrock1963, Hairer1996}: ROS2S (2nd order; \citealt{ROS2S}), Rodas3P (3rd order), Rodas4P (4th order), and Rodas5P (5th order; \citealt{Rodas5P}); which solver is used for a given problem is chosen at compile-time, and we present tests of the solvers' relative performance in \autoref{sec:performance}. All our solvers have the property that they conserve every linear invariant of the system to machine precision, including the one that expresses photon conservation. However, they are not positivity-preserving, so we floor any slightly negative number density at the end of the integration, which in problems that require such flooring limits photon conservation to the level of tolerance of the integrator. The integrators use adaptive sub-stepping for error control. We estimate our error using a local error norm
\begin{equation}
    \|\boldsymbol{\delta}\| = \left[ \frac{1}{N_y} \sum_{i=1}^{N_y} \left( \frac{\delta_i}{\epsilon_{{\rm abs},i} + \epsilon_{{\rm rel},i}\,\max\left(|y_i|,\,|y_i^{\rm new}|\right)} \right)^2 \right]^{1/2},
    \label{eq:error_norm}
\end{equation}
where $N_y$ is the number of components of $\mathbf{y}$ that are used to control the step size, $\delta_i$ is the local error in the $i$-th component of the state vector, $y_i$ and $y_i^{\rm new}$ are the values of that component at the start and the end of the substep, and $\epsilon_{{\rm abs},i}$ and $\epsilon_{{\rm rel},i}$ are the absolute and relative tolerances for that component. If the norm $\|\boldsymbol{\delta}\|$ is greater than one, the substep is rejected and a smaller step size is chosen for the next attempt. Otherwise, the substep is accepted. Not every component in the state vector $\mathbf{y}$ need be included in the error norm: the energy deposited in low-frequency groups $\Delta E_{r,g}$, the energy deposited in dust $\Delta E_d$, and the reduced fluxes of the high-frequency groups $\boldsymbol{f}_g$ must be integrated along with the rest of the system to ensure energy and momentum conservation (which is enforced by the same conservation of linear invariants property that guarantees us photon conservation), but they do not appear in the RHS function $\dot{\mathbf{y}}$ and thus they do not affect the error budget. For this reason, we omit them from the list of error-controlled quantities.

At the end of the integration, we convert the photon number densities $n_{\gamma,g}$ in the high-frequency groups back to energy densities, $E_g = n_{\gamma,g} \langle h\nu\rangle_g$, and update the corresponding radiation fluxes, $\boldsymbol{F}_g = \boldsymbol{f}_g E_g$. We also add the momentum of the absorbed photons to the gas, modifying the gas momentum as $\rho\boldsymbol{v} \mapsto \rho\boldsymbol{v} - \sum_g\Delta\boldsymbol{F}_g/c^2$, where $\Delta\boldsymbol{F}_g$ is the change in the flux of group $g$ from the start to the end of the integration, and making a corresponding change in the gas total energy while leaving the gas internal energy unchanged; this represents the work done by photons on moving gas, corresponding to the $\alpha_g\boldsymbol{v}\cdot\boldsymbol{F}_g/c$ term in \autoref{eq:rhd_state_flux_source_discretized_rsla}.

In principle we should also make a corresponding change in the radiation energy so that the total energy is conserved, corresponding to the term $-\alpha_g\boldsymbol{v}\cdot\boldsymbol{F}_g/c$ contained in $-c\,G^{0}_{g}$ on the right-hand side of \autoref{eq:rsla_chemical_erad}. However, we omit this change in the radiation energy, for the following reason: in order to ensure photon conservation, we treat our high-frequency groups as discretized by photon number rather than energy, with the conversion between the two assuming fixed mean photon energies. Changing the energy of such a group therefore adds or removes photons, which would break photon conservation. Physically, the true mechanism by which the radiation gains or loses this energy is via a small Doppler shift that changes its frequency distribution while leaving the photon number unchanged. Representing this shift would require that we model transport in frequency space within or between groups, which we do not track. Consequently, the photochemistry update conserves photon number exactly, but gas plus radiation energy only to zeroth order in $v/c$.

\subsubsection{Dust solver} \label{sec:methods:dust}

The dust solver computes the implicit source terms $\mathcal{S}_g$ of the low-frequency bands during the two stages of the IMEX update, \autoref{eq:thermal_stage1} and \autoref{eq:thermal_stage2}. \quokka treats the imperfect thermal coupling between dust and gas via the collisional term $\Psi_{\rm gd}$ in \autoref{eq:dust_temp_rsla}; however, in all the calculations in this paper we adopt the fully decoupled limit, $\Psi_{\rm gd} = 0$, and we defer tests of the partially coupled case to future work. In this limit the gas temperature is determined by the chemical network, while the dust extracts energy and momentum from the radiation field but neither heats nor cools the gas.

For each implicit stage of duration $\Delta t_{\rm K}$ (which is equal to $\Delta t_{\rm rad}$ during the first IMEX stage and to $\Delta t_{\rm rad}/2$ during the second stage) we solve the implicit system
\begin{align}
    E_g - E_g^{*} &= R_g + \frac{\chat}{c}\left(S_g + Q_g\right)\Delta t_{\rm K}, \qquad g = 1, \ldots, N_{g,\rm lo}, \label{eq:dust_Eg} \\
    \sum_{g=1}^{N_{g,\rm lo}} R_g &= \frac{\chat}{c}\,\frac{\Delta t_{\rm K}}{\Delta t_{\rm rad}}\,\Delta E_{d}, \label{eq:dust_balance}
\end{align}
where
\begin{equation}
    R_g \equiv \chat\,\Delta t_{\rm K}\,\chi_{0E,g}\left[\frac{4\pi}{c} B_g(T_d) - E_g\right]
    \label{eq:dust_Rg}
\end{equation}
is the net energy per unit volume emitted by the dust into group $g$, $E_g^{*}$ denotes the radiation energy density following the transport contribution for the stage, $S_g$ denotes the stellar source, $Q_g = \Delta E_{r,g}/\Delta t_{\rm rad}$ denotes the chemical emission, and $\Delta E_{d}$ is the energy absorbed by dust from the high-frequency groups during the photochemistry step. \autoref{eq:dust_Eg} represents the backward Euler update for the low-frequency groups, and \autoref{eq:dust_balance} corresponds to \autoref{eq:dust_temp_rsla} with $\Psi_{\rm gd} = 0$, i.e., the dust re-emits into the low-frequency groups all energy absorbed from the high-frequency groups. The coupled system is solved with a Newton--Raphson iteration for the variables $(T_d, R_1, \ldots, R_{N_{g,\rm lo}})$; the gas energy does not enter this system.

\section{Computational performance} \label{sec:performance}

In this section, we discuss the computational performance of our photochemistry implementation. As mentioned in Section~\ref{sec:methods:photochemistry}, we have four different integrators, and the absolute and relative tolerances can be set for each variable in the state vector. Here, we review the choice of integrator and the choice of tolerance, and their effect on the computational performance and accuracy of our results. We use the D-type expansion of an \ion{H}{2} region as a benchmark problem. The complete problem setup is described in Section~\ref{sec:results:rt_rsla_photochemistry_hydro:dtype}, and we use the notation of that section here.

\subsection{Choice of tolerance} \label{sec:performance:tolerance}

We first discuss the choice of tolerances, since the tolerance in the ODE solver obviously has a large impact on its performance. The error norm in \autoref{eq:error_norm} has a relative and an absolute tolerance for every variable. The relative tolerance ($\epsilon_{\rm rel}$) controls the relative error in each variable. However, the value of a variable can go close to zero, and the integrator can then take very small steps to control the relative error, trying to resolve a variable that is effectively zero. Therefore, \autoref{eq:error_norm} also has an absolute tolerance for every variable, which sets the allowed error when the variable is small. In this section, we discuss how we set the absolute and relative tolerances for each variable in the state vector.

The absolute tolerance for any variable is set by the smallest value of that variable that we consider significant. We denote this scale by $s_i$ for variable $i$. We then set the absolute tolerance to $\epsilon_{{\rm abs},i} = \epsilon_{\rm rel}\,s_i$, where $\epsilon_{\rm rel}$ is the relative tolerance, which is $\ll 1$ and is the same for all variables. Then, everything is accurate to the same relative tolerance, including the smallest value we care about. The choice of $s_i$ is necessarily problem-dependent -- a negligibly small species density in a simulation of Galactic molecular clouds and \ion{H}{2} regions may be a very significant density in a simulation of the intergalactic medium. We therefore motivate our choice of $s_i$ values relative to the particular test problem we are considering. Our specific choices are:
\begin{enumerate}
    \item \textbf{Species number densities:} for the \ion{H}{2} region test problem presented in Section~\ref{sec:results:rt_rsla_photochemistry_hydro:dtype}, the least abundant species inside the ionised region is neutral hydrogen, H$^0$, which matters because it provides opacity to ionising photons. We therefore choose our absolute density scale to correspond to a density such that that amount of H$^0$ would represent a non-negligible optical depth; quantitatively, we set our scale such that $\tau = \sigma_{\rm pi} s_{\rm H^0} R_{\rm I} \lesssim 1$, where $\sigma_{\rm pi}$ is the photoionization cross section of a neutral atom, $s_{\rm H^0}$ is our absolute tolerance on the H$^0$ number density, and $R_{\rm I}$ is the radius of the ionised region. This ensures that a density error of order $\epsilon_{\rm rel} s_i$, with $\epsilon_{\rm rel} \ll 1$, represents a small error in the optical depth. For parameters of the test and the radius of the ionised region at its largest extent, a tolerance $s_{\rm H^0} = 10^{-3}$ cm$^{-3}$ is sufficient to guarantee this, so we adopt this absolute tolerance for H$^0$ and all other species.
    \item \textbf{Gas energy:} The coldest gas is the neutral medium at $\approx37$~K. We use $s_e = 10^{8}\,{\rm erg\,g^{-1}}$, which is about the specific internal energy of neutral gas at $1~\mathrm{K}$.
    \item \textbf{Photons:} The photon density that matters is the one at the ionisation front, where the photons are absorbed. Most photons from the source are absorbed by recombining gas inside the ionised region, and only those that ionise new gas reach the front. Recombinations balance the source, so the ionised density falls as $n_{\rm i} \propto R_{\rm I}^{-3/2}$, and the ionised region gains ions at the rate $2\pi R_{\rm I}^2 n_{\rm i}\dot R_{\rm I}$. Each new ion takes one photon, so the photon flux at the front is $F = n_{\rm i}\dot R_{\rm I}/2$. The stored radiation crosses the ionised region at $\chat$, so the stored photon density at the front is $F/\chat$. This density is smallest at the end of the run. There, \autoref{eq:hosokawa_inutsuka} gives $R_{\rm I} \approx 4\,R_{\rm S}$, $n_{\rm i} \approx 18$~cm$^{-3}$ and $\dot R_{\rm I} \approx 4.7$~km~s$^{-1}$, so $F/\chat \approx 0.14$~cm$^{-3}$. We therefore adopt $s_\gamma = 0.1$ cm$^{-3}$.
\end{enumerate}

Now that we have specified absolute scales, the remaining step is to choose a value for the relative tolerance $\epsilon_{\rm rel}$. To do so we run the test of Section~\ref{sec:results:rt_rsla_photochemistry_hydro:dtype} using the ROS2S integrator and values of $\epsilon_{\rm rel}$ from $10^{-5}$ to $10^{-1}$ in factor of 10 steps. We measure the accuracy using the error norm defined by \autoref{eq:D_type_error}, which measures the difference between the numerical and analytic solution for D-type front expansion, at the end of the simulation. We measure the computational cost by $\tau_{\rm sub}$, the wall time of one radiation subcycle per cell, excluding the hydrodynamic update and output. Here we average $\tau_{\rm sub}$ over the whole run. All runs use one graphics compute die (GCD) of an AMD Instinct MI250X GPU on the Setonix supercomputer.

\begin{figure}
    \centering
    \includegraphics[width=\columnwidth]{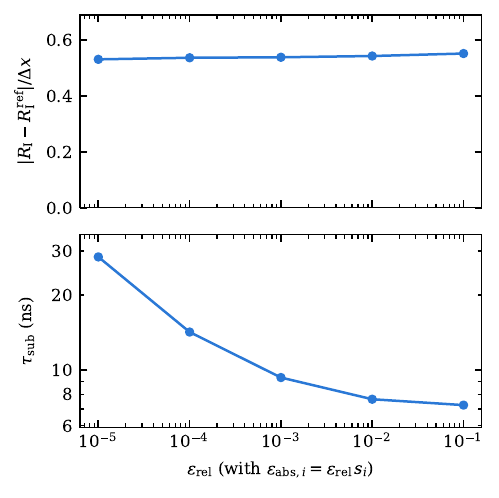}
    \caption{Solution error (\autoref{eq:D_type_error}; top panel) and computation time per radiation subcycle per cell $\tau_{\rm sub}$ (bottom panel) as a function of relative tolerance $\epsilon_{\rm rel}$ in the ODE solver.}
    \label{fig:tolerance_scaled}
\end{figure}

Figure~\ref{fig:tolerance_scaled} shows the results of this sweep. The top panel shows the error in the radius, in units of the cell width. The bottom panel shows $\tau_{\rm sub}$. The figure shows that the error in the front position is $\approx0.5$ cells with almost no dependence on $\epsilon_{\rm rel}$, while $\tau_{\rm sub}$ falls as $\epsilon_{\rm rel}$ increases, from $28.5$~ns at $\epsilon_{\rm rel}=10^{-5}$ to $7.7$~ns at $\epsilon_{\rm rel}=10^{-2}$. Beyond this, it changes little, reaching $7.3$~ns at $\epsilon_{\rm rel}=10^{-1}$. We therefore choose $\epsilon_{\rm rel}=10^{-2}$.

\subsection{Choice of integrator} \label{sec:performance:integrator}

\begin{figure}
    \centering
    \includegraphics[width=\columnwidth]{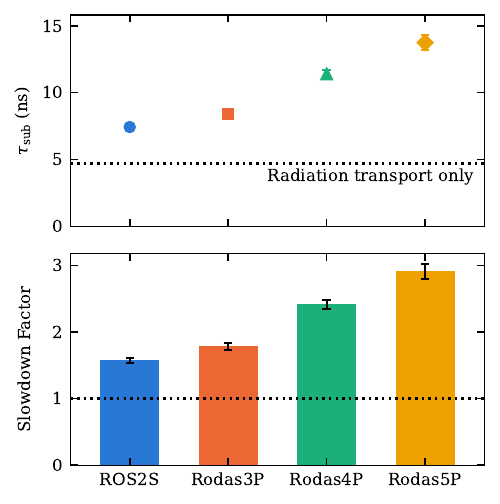}
    \caption{Cost of the four integrators for the D-type problem at $128^3$ resolution on one MI250X GCD, with $\epsilon_{\rm rel}=10^{-2}$ and $\epsilon_{{\rm abs},i}=\epsilon_{\rm rel}\,s_i$. Values are the mean over ten consecutive 10-step intervals after $1\,t_{\rm D}$; error bars show the standard deviation. $\tau_{\rm sub}$ is the wall time of one radiation subcycle per cell, including the photochemistry update; $\tau_{\rm RT}$ is the same quantity with photochemistry switched off. Top: $\tau_{\rm sub}$ for each integrator. The dotted line shows $\tau_{\rm RT}$. Bottom: slowdown factor $\tau_{\rm sub}/\tau_{\rm RT}$.}
    \label{fig:integrator_choice}
\end{figure}

Having fixed our tolerances, we next test the performance of our four integrators, using the same problem from Section~\ref{sec:results:rt_rsla_photochemistry_hydro:dtype} as in our test of ODE tolerance. We begin our performance measurement at a time $1\,t_{\rm D}$ in the simulation, in order to exclude the initial startup phase when the ionisation front is first expanding but hydrodynamic evolution has not yet begun.
From this point we measure the runtime of ten consecutive 10-step intervals (100 steps in total), and report the mean and standard deviation of $\tau_{\rm sub}$ for each integrator in the top panel of Figure~\ref{fig:integrator_choice}. The bottom panel shows the slowdown factor $\tau_{\rm sub}/\tau_{\rm RT}$, where $\tau_{\rm RT}$ is the time we measure in a baseline simulation where we calculate radiative transfer but disable photochemistry, so that the ODE solver does not run; this enables us to isolate the performance of the ODE solver alone. Our measurements give $\tau_{\rm RT} \approx 4.7$ ns.

The figure shows that ROS2S is the fastest integrator, with $\tau_{\rm sub}\approx7.4$~ns and thus a slowdown factor of $\approx1.6$. This is slightly below the $7.7$~ns of Section~\ref{sec:performance:tolerance}, because that value is an average over the whole run, and the cost per step grows during the run. The slowdown grows with the order of the Rosenbrock method, to $1.79$ for Rodas3P, $2.41$ for Rodas4P and $2.90$ for Rodas5P. The standard deviation over the intervals is at most 4\% of the mean for every run.

These timings include GPU-specific optimizations. On the GPU, the photochemistry update for each cell runs in its own thread. We limit the number of registers per thread, so that two groups of threads (wavefronts) fit on each SIMD unit of the GPU at the same time. This may not be possible for all networks or on all GPUs. Furthermore, the number of steps that the integrator takes also depends on the stiffness of the ODE system it is solving. Therefore, the numbers in this section depend on the network, the problem and the hardware, and they should be taken as representative rather than general.

\subsection{Implications for the computational cost of our method}

The results of this section show that a low-order integrator (ROS2S) with a relatively loose tolerance gives accurate results. This is possible because our integrators conserve every linear invariant of the system, including the one that expresses photon conservation. For this choice, our tests demonstrate that we can compute photochemistry at a cost that is only $\approx 1.6\times$ that of pure radiative transfer, a very modest cost.

Moreover, there is an even larger, hidden computational advantage to our approach. Methods that operator-split radiative transfer and chemistry, as in \textsc{RAMSES-RT} \citep{AubertTeyssier2008, RosdahlEtAl2013} and \textsc{AREPO-RT} \citep{KannanEtAl2019, Peter23a, Peter25a}, must sub-cycle the chemistry update within each radiation step in order to avoid severe violations of photon conservation due to operator splitting error. In \textsc{RAMSES-RT}, for example, each chemistry sub-step is limited so that no quantity changes by more than 10\% (the ``10\% rule''). Our method, by contrast, imposes no such restriction, because it is photon-conserving by construction; the linearly implicit Rosenbrock integrator we use is robust for stiff systems and typically covers a full radiation step in only a few internal steps.

\section{Tests} \label{sec:tests}

We validate the implementation described in \autoref{sec:methods} with a sequence of tests of increasing physical complexity: a zero-dimensional photoionization test isolating the coupled chemistry-radiation ODE integration from spatial transport (\autoref{sec:results:photochemistry}); the classical Str\"omgren-sphere expansion problem, with and without recombination, used both to test photon conservation and to validate the ionization-front radius against a semi-analytic solution (\autoref{sec:results:rt_photochemistry}); the same Str\"omgren sphere with a reduced speed of light (\autoref{sec:results:rt_rsla_photochemistry}); the D-type expansion of an ionization front coupled to gas dynamics, with a hydrogen and a hydrogen--helium network (\autoref{sec:results:rt_rsla_photochemistry_hydro}); and finally an AMR simulation of a radiation pressure-dominated \ion{H}{2} region with dust absorption, re-emission and radiation pressure (\autoref{sec:results:rt_rsla_photochemistry_hydro_dust}).

\subsection{Zero-dimensional photoionization test} \label{sec:results:photochemistry}

We first switch off hydrodynamics and AMR and test our chemistry-radiation ODE integrator in isolation, using a spatially uniform photoionization test. The radiation flux is zero, so radiation transport has no effect. We use a simple photochemistry network, with a single high-frequency band ranging from $h\nu_{-} = 13.6~\ev$ to $h\nu_{+} = 26.0~\ev$ (giving mean photon energy $\langle h\nu\rangle = 18.5$ eV -- \autoref{eq:mean_photon_energy}), three species -- electrons ($e^-$), neutral hydrogen (H$^0$), and ionized hydrogen (H$^+$) connected by two reactions -- photoionization (${\rm H}^0 + \gamma \to {\rm H}^+ + e^-$, with rate $\mathcal{R}_{\rm pi}$) and radiative recombination (${\rm H}^+ + e^- \to {\rm H}^0$, with rate $\mathcal{R}_{\rm rec}$, treated using the on-the-spot approximation). We assume that all of the change in chemical energy associated with a recombination plus the additional amount associated with the kinetic energy of the recombining electron is radiated, and because we do not include the lower-frequency bands into which photons are emitted during a radiative recombination we treat this as a chemical cooling term $Q_{\rm S}$ rather than a radiative emission term that contributes to the time-like component of the radiation four-force vector $cG^0_g$ for a lower-energy group.

The rate of the photoionization reaction is, per \autoref{eq:photoreaction_rate_group},
\begin{equation}
    \mathcal{R}_{\rm pi} = \chat\,\sigma_{\rm pi}\,n_{\rm H^0}\, \frac{E_g}{\langle h\nu\rangle},
    \label{eq:dtype_photoionization_rate}
\end{equation}
where $E_g$ is the radiation energy density in the one group, and $\sigma_{\rm pi} \approx 3.24\times 10^{-18}$ cm$^2$ is the mean cross section computed from \autoref{eq:mean_cross_section}. This value is computed from the frequency-dependent photoionization cross section of \citet{HeaysEtAl2017}. The associated rate of change in gas thermal energy is
\begin{equation}
    Q_{\rm pi} = -\mathcal{R}_{\rm pi} I_{\rm H},
\end{equation}
where $I_{\rm H} = 13.6$ eV is the hydrogen ionization potential. Since the gas also gains an energy $\langle h\nu\rangle$ from the radiation field per ionization (via the $cG^0_g$ term in $\mathsf{S}_U$), the net energy change per ionization is $\langle h\nu\rangle - I_{\rm H} \approx 4.9$ eV.

The rate of the radiative recombination reaction is
\begin{equation}
    \mathcal{R}_{\rm rec} = \alpha_B n_e n_{\rm H^+},
\end{equation}
where $\alpha_B$ is the case B recombination coefficient \citep{Draine11a}
\begin{equation}
    \alpha_B = 2.63\times10^{-13}\,(T_0/10^4)^{-0.7}\ {\rm cm^3\,s^{-1}}. \label{eq:dtype_recombination_coefficient}
\end{equation}
and $T_0 = T/1\,\mathrm{K}$ is the gas temperature in units of K. The associated change in gas thermal energy is \citep{KrumholzEtAl2007HII}
\begin{equation}
    Q_{\rm rec} = -\mathcal{R}_{\rm rec} \alpha_B^{-1} \lambda_{\rm rec} k_B T,
\end{equation}
with
\begin{equation}
    \lambda_{\rm rec} =
    \begin{cases}
        6.1\times10^{-10}\,T_0^{-0.89}, & T \geq 100\ {\rm K}, \\
        0, & T < 100\ {\rm K}.
    \end{cases}
\end{equation}
Note that this expression is the net change in thermal energy assuming that what is lost to radiation is both the binding energy $I_{\rm H}$ of the recombined hydrogen and an additional amount corresponding to the kinetic energy of the electron. The rate of gas internal energy change is $Q_{\rm S} = Q_{\rm pi} + Q_{\rm rec}$. This completes the specification of all the source terms in $\mathsf{S}_U$.

We run this test with an initial neutral hydrogen number density $n_{\rm H^0} = 100~{\rm cm^{-3}}$, initial electron and ionized hydrogen number densities $n_e = n_{\rm H^+} = 10^{-10}~{\rm cm^{-3}}$, initial photon number density $n_\gamma = E_g / \langle h\nu\rangle = 5\times10^{3}~{\rm cm^{-3}}$, and initial gas temperature $T = 10^3~{\rm K}$. The reduced speed of light is set to the true speed of light, i.e., $\chat/c = 1$. The test is run for a total time of $t_{\rm final} = 10^4~{\rm s}$ in steps of $50~{\rm s}$. We use the second-order Rosenbrock method ROS2S with an analytic Jacobian, an integrator relative tolerance of $5\times10^{-8}$ for all variables, and absolute tolerances of $10^{-6}~{\rm cm^{-3}}$ for the species, $5\times10^{-6}~{\rm cm^{-3}}$ for the photon number density, and $5\times10^{2}~{\rm erg\,g^{-1}}$ for the specific internal energy.

We compare the resulting evolution of the quantities involved against a reference solution computed independently. For the system we have just described, the species abundances, photon density, and gas temperature are governed by the ODE system
\begin{align}
    \dot{n}_e &= \mathcal{R}_{\rm pi} - \mathcal{R}_{\rm rec}, \label{eq:onezone_electrons} \\
    \dot{n}_{\rm H^0} &= -\mathcal{R}_{\rm pi} + \mathcal{R}_{\rm rec}, \label{eq:onezone_HI} \\
    \dot{n}_{\rm H^+} &= \dot{n}_e, \label{eq:onezone_HII} \\
    \dot{n}_\gamma &= -\mathcal{R}_{\rm pi}, \label{eq:onezone_photons} \\
    \rho\,\dot{e} &= \mathcal{R}_{\rm pi} \langle h\nu\rangle + Q_{\rm pi} + Q_{\rm rec}.\label{eq:onezone_energy}
\end{align}
We integrate this system of ODEs in \textsc{Julia} with the \textsc{CVODE\_BDF} solver \citep{CVODE_BDF}, using absolute and relative tolerances of $10^{-14}$.

\begin{figure}
    \centering
    \includegraphics[width=\columnwidth]{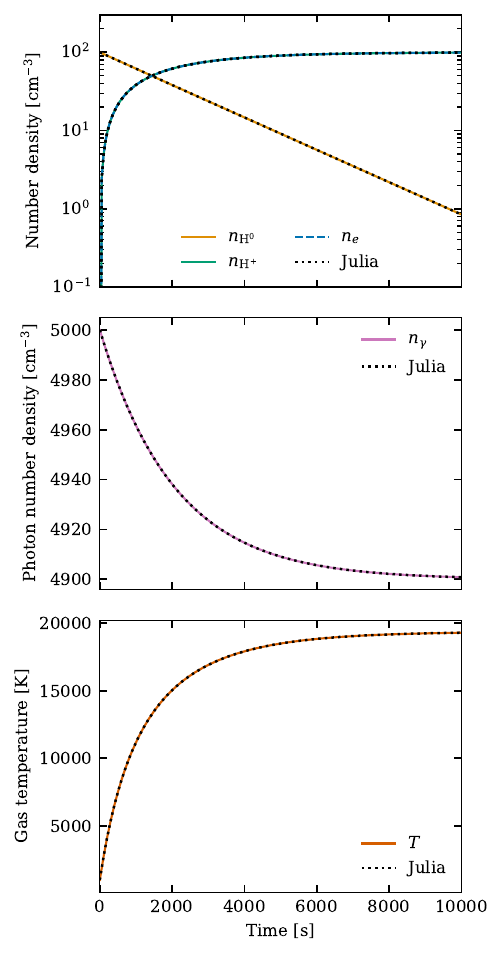}
    \caption{Electron, neutral hydrogen, and ionized hydrogen number densities (top), photon number density (middle), and gas temperature (bottom) versus time for the zero-dimensional photoionization test with gas energy coupling included. Coloured lines show \quokka; black dotted lines show the independent \textsc{Julia} reference solution.}
    \label{fig:onezone-species}
\end{figure}

\begin{figure}
    \centering
    \includegraphics[width=\columnwidth]{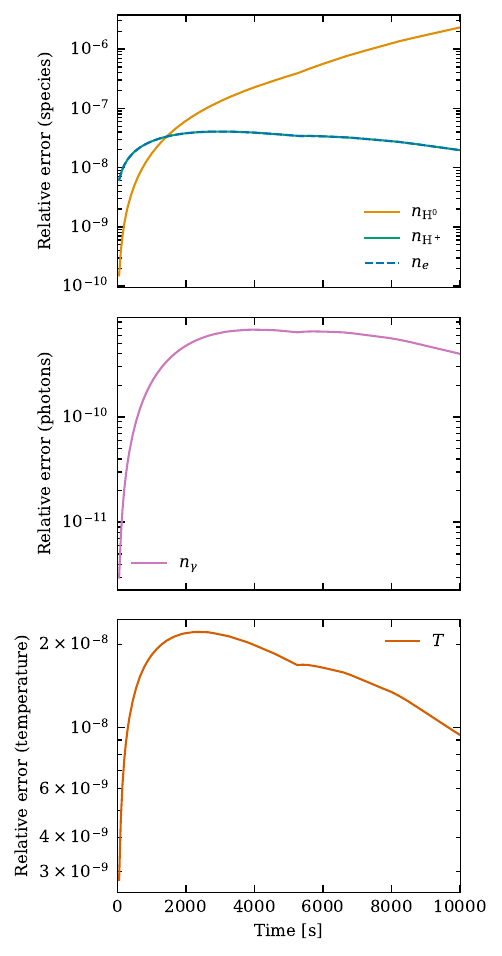}
    \caption{Same as \autoref{fig:onezone-species}, but now showing the relative error between the \quokka~and reference solutions.}
    \label{fig:onezone-errors}
\end{figure}

\autoref{fig:onezone-species} shows the time evolution of the species number densities and the gas temperature, comparing our \quokka~result to the \textsc{Julia} reference solution. Figure~\ref{fig:onezone-errors} shows the relative error of our solution with respect to the reference solution. The relative error in the electron and ionized hydrogen densities and in the temperature is comparable to the integrator relative tolerance.

\subsection{RT+Photochemistry} \label{sec:results:rt_photochemistry}

Having tested our integrator in isolation, we next test the coupling of radiation transport to photochemistry. For all the tests in this section we use the same single high-frequency band as in \autoref{sec:results:photochemistry}, i.e., $h\nu_- = 13.6$ eV and $h\nu_+ = 26.0$ eV, and a network with the same three species -- H$^0$, H$^+$, and $e^-$.

\subsubsection{Photon Conservation} \label{sec:results:rt_photochemistry:photonconservation}

As mentioned earlier, the implicit Rosenbrock integrator preserves all linear invariants of the network, so it conserves the sum of photons and ionized atoms to a high precision; violations of photon conservation occur only because the integrator is not positivity-preserving, so a number density can become slightly negative and must be floored. Therefore, we start by testing the photon-conserving property of our implementation. We set up a problem with a single point source of ionizing photons placed at the centre of the simulation domain, which we place at the origin. The source injects photons at a fixed rate $\dot{N}_\gamma$, distributed over a Wendland C2 kernel with a radius $h = 2\Delta x$, i.e., a radius of twice the cell size. In terms of the quantities defined in \autoref{sec:methods}, we set the source function in cell $i$ to
\begin{equation}
    S_{g,i} = \frac{\dot{N}_\gamma \langle h\nu\rangle}{\Delta V} \left(\frac{w_i}{\sum_j w_j}\right),
\end{equation}
where $\Delta V$ is the volume of a cell (which is the same for all cells in this calculation without AMR). The cell weight is $w_i = (1-q_i)^4(1+4q_i)$ for $q_i = r_i/h \leq 1$, and 0 for $q_i > 1$, where $r_i$ is the distance of the centre of cell $i$ from the source. The sum in the denominator runs over all cells, so the source injects exactly $\dot{N}_\gamma$ photons per unit time. We deposit the photons of every point source in this paper in the same way.

For this test we disable recombination, so we have $\mathcal{R}_{\rm rec} = 0$ the network reduces to
\begin{equation}
    \dot{n}_e = \dot{n}_{\rm H^+} = -\dot{n}_{\rm H^0} = -\dot{n}_\gamma = \chat\,\sigma_{\rm pi}\,n_{\rm H^0}\,n_\gamma.
    \label{eq:photonconservation-network}
\end{equation}
This corresponds to a simple photon-electron balance, where each photoionization event creates one free electron and destroys one photon. For a medium of fixed neutral hydrogen number density $n_{\rm H}$ at time $t=0$, the front radius $R_{\rm I}$ is given by the implicit equation
\begin{equation}
    \frac{t}{t_{\rm c}} = \frac{R_{\rm I}}{R_{\rm c}} + \frac{1}{12}\left(\frac{R_{\rm I}}{R_{\rm c}}\right)^3,
    \label{eq:photonconservation_front}
\end{equation}
where $R_{\rm c} = (\dot N_\gamma/16\pi n_{\rm H}c)^{1/2}$ and $t_{\rm c} = R_{\rm c}/c$ are the characteristic radius and time, respectively. Note that this expression properly includes the finite number of photons ``in flight'' at any given time (represented by the first term), which we must be careful to include when checking for exact photon number conservation.

We set up a simulation domain with a uniform neutral hydrogen number density $n_{\rm H} = 10^{-3}\,{\rm cm^{-3}}$, and a source emitting $\dot N_\gamma = 4\times10^{51}\,{\rm s^{-1}}$ at the centre of a cubic domain that extends $L \approx 4.7\,{\rm kpc}$ from the source in each direction, with reflecting boundary conditions. The domain is discretized into $128^3$ cells, and we set the reduced speed of light to the true speed of light, $\chat = c$. This corresponds to a characteristic radius of $R_{\rm c}\approx0.53\,{\rm kpc}$ and a characteristic time of $t_{\rm c}\approx1.72\,{\rm kyr}$. The simulation is run for a total time of $50\,t_{\rm c}$. We disable hydrodynamics and only evolve photochemistry.

\begin{figure}
    \centering
    \includegraphics[width=\columnwidth]{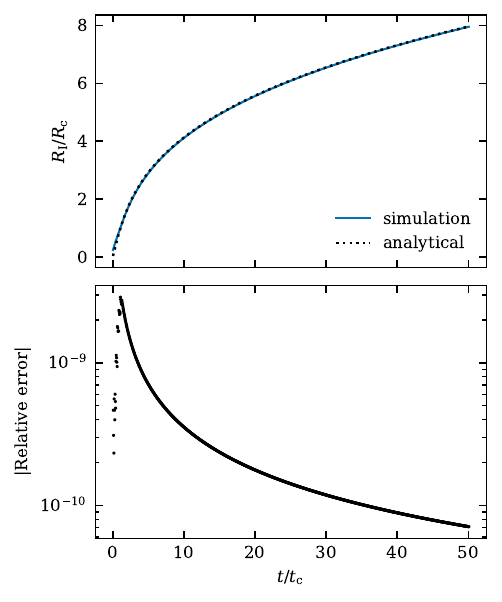}
    \caption{(Top): The numerical ionization front radius $R_{\rm I}$ is shown in blue. The black dotted line shows the analytic solution (\autoref{eq:photonconservation_front}). The slight deviation in the beginning is due to the finite size of the radiation deposition kernel. (Bottom): Relative error in the photon conservation. The error stays below $3\times10^{-9}$. It is set by the absolute tolerance of the species, not by the integrator.}
    \label{fig:stromgren_photon_cons}
\end{figure}

The top panel of \autoref{fig:stromgren_photon_cons} shows the numerical ionization front radius $R_{\rm I}$, defined as
\begin{equation}
    R_{\rm I} = \left(\frac{3V_{\rm ion}}{4\pi}\right)^{1/3}, \qquad V_{\rm ion} = \sum_i\left(1-x_{{\rm H^0},i}\right)\Delta V_i,
    \label{eq:effective_ionized_radius}
\end{equation}
where $x_{{\rm H^0},i} = n_{{\rm H^0},i} / (n_{{\rm H^0},i} + n_{{\rm H^+},i})$ is the neutral hydrogen fraction in cell $i$. In words, we define $R_{\rm I}$ as the radius of a sphere whose volume is equal to the volume occupied by ionized gas. The analytic and numerical radii match essentially perfectly. The bottom panel shows the absolute value of the relative error in the photon conservation, which we define numerically as
\begin{equation}
    \mathrm{rel.~err.} = \frac{\Delta V \sum_i \left(E_i/\langle h\nu\rangle + n_{{\rm H^+,i}}\right)}{\dot{N}_\gamma t} - 1,
    \label{eq:rel_err_defn}
\end{equation}
where $E_i$ and $n_{{\rm H^+},i}$ are the radiation energy density and H$^+$ density in cell $i$, $t$ is the simulation time, and the summation is over all cells. Intuitively, the numerator in \autoref{eq:rel_err_defn} is the sum of the number of photons plus the number of ionized atoms present in all cells at a given time, and the denominator is the total number of photons that the source has provided up to that time. The relative error stays below $3\times10^{-9}$ over the whole run. Almost all of it builds up before $t\approx2\,t_{\rm c}$, while the front is within a few cells of the source and the high photon density drives the neutral hydrogen density so low that we must floor it numerically. Afterwards the error falls as $1/t$, to $7\times10^{-11}$ at the end of the run as flooring ceases to occur and our integrator's exact preservation of linear invariants begins to drive the error back down to machine precision levels. We have verified that, if we artificially increase the radius over which photons are deposited to avoid the initial high concentration that necessitates flooring, the photon conservation error remains at levels of $\sim 10^{-15}$ at all times, as expected.

\subsubsection{Str\"omgren sphere} \label{sec:results:rt_photochemistry:stromgren}

Having shown that the photon conservation is maintained to the expected level, we next test our implementation against the classical Str\"omgren sphere problem. Assuming local ionization equilibrium and a finite light travel time, the ionization front radius $R_{\rm I}$ is given by
\begin{eqnarray}
    \frac{dR_{\rm I}}{dt}&=&\frac{u(R_{\rm I})}{u(R_{\rm I})/c+4\pi R_{\rm I}^2n_{\rm H}x(R_{\rm I})}\,,\label{eq:stromgren_1}\\
    \frac{du}{dr}&=&-4\pi r^2\alpha_B n_{\rm H}^2x^2\,,\label{eq:stromgren_2}\\
    x^2&=&(1-x)\frac{\sigma_{\rm pi} u}{4\pi r^2\alpha_B n_{\rm H}}\,,
    \label{eq:stromgren_3}
\end{eqnarray}
where $u(r)$ is the number of photons crossing a shell at radius $r$ per unit time, $x(r)$ is the ionized fraction at that radius, and $\alpha_B$ is the recombination coefficient. The relevant characteristic scales are the Str\"omgren radius $R_{\rm S} = (3\dot N_\gamma/4\pi n_{\rm H}^2\alpha_B)^{1/3}$ and the Str\"omgren time (recombination time) $t_{\rm S} = 1/n_{\rm H}\alpha_B$.

The problem setup is similar to the photon conservation test, except that we now turn on recombination fixing the recombination coefficient to $\alpha_B = 2.63\times10^{-13}\,{\rm cm^3\,s^{-1}}$ (corresponding to $T_0 = 10^4$) rather than allowing it to depend on temperature, and since in this case the temperature does not affect the chemical evolution we do not evolve it. The simulation domain extends $L\approx 1.27\,R_{\rm S}$ from the source in each direction and the simulation is run for $2.5\,t_{\rm S}$.

\begin{figure}
    \centering
    \includegraphics[width=\columnwidth]{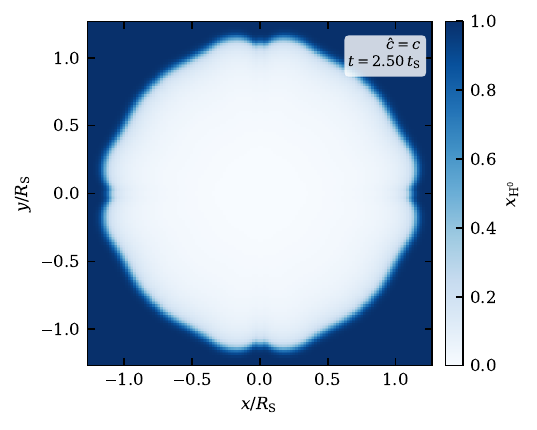}
    \caption{Snapshot of the neutral fraction $x_{\rm H^0} = n_{\rm H^0} / (n_{\rm H^0} + n_{\rm H^+})$ of the Str\"omgren sphere at $t = 2.5\,t_{\rm S}$ at $128^3$ resolution, in the plane $z=\Delta z/2$ just above the source.}
    \label{fig:stromgren_snapshot}
\end{figure}

\begin{figure}
    \centering
    \includegraphics[width=\columnwidth]{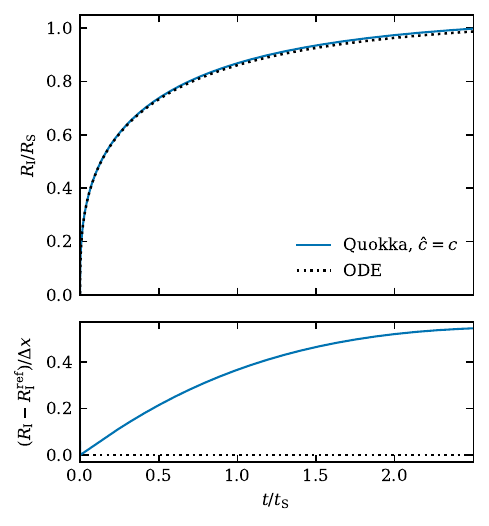}
    \caption{Top: The numerical ionization front radius $R_{\rm I}$ is shown in blue. The black dotted line shows the ODE solution from Equations~\eqref{eq:stromgren_1}--\eqref{eq:stromgren_3}. Bottom: Error in the ionization front radius compared to the ODE solution, normalized by the cell size. The error stays below $0.6$ cells.}
    \label{fig:stromgren_profile}
\end{figure}

\autoref{fig:stromgren_snapshot} shows a snapshot of the neutral fraction of the Str\"omgren sphere at $t = 2.5\,t_{\rm S}$. Small anisotropies are visible along the grid due to the finite size of the radiation deposition kernel. The top panel of \autoref{fig:stromgren_profile} shows the radius of the ionization front in the simulation $R_{\rm I}$ -- again defined as in \autoref{eq:effective_ionized_radius} -- and the bottom panel shows the error in the ionization front radius compared to the ODE solution, normalized by the cell size. The error grows slowly with time, but stays below $0.6$ cells.

\subsection{RT+RSLA+Photochemistry} \label{sec:results:rt_rsla_photochemistry}

As mentioned earlier, explicit radiation transport is slow because the timestep is limited by the light-crossing time of a cell. Therefore, we next switch on the reduced speed of light approximation (RSLA) in the Str\"omgren sphere test and compare the results against the ODE solution computed with the true speed of light; the goal of the test is to verify that our version of the RSLA maintains photon conservation and produces the correct expansion speed for ionization fronts. The simulation setup is identical to that in \autoref{sec:results:rt_photochemistry:stromgren} except that we now use $\chat/c = 10^{-1}, 10^{-2}$ and $10^{-3}$ rather than unity.

\begin{figure}
    \centering
    \includegraphics[width=\columnwidth]{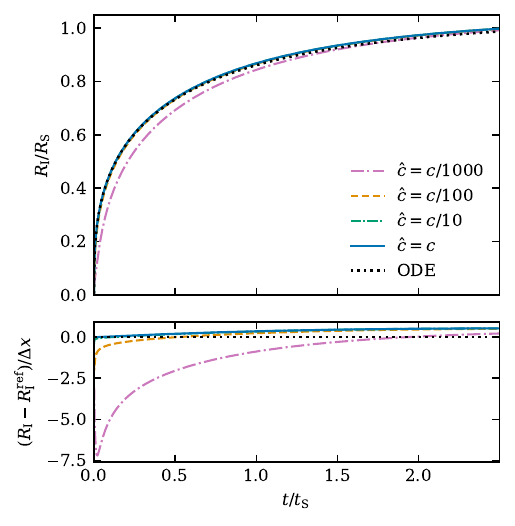}
    \caption{Same as \autoref{fig:stromgren_profile}, but now for solutions computed with different reduced speed of light values $\chat$, as indicated in the legend.}
    \label{fig:stromgren_rsla}
\end{figure}

We show the front radius as a function of time for these tests in \autoref{fig:stromgren_rsla}. We see that the RSLA calculations all agree with the ODE solution and the \quokka~solution with no reduction in the speed of light at late times. Early-time deviations are visible for the $\chat/c = 10^{-3}$ case, and for $\chat/c=10^{-2}$ to some extent, and occur only because the finite light travel time means that more photons are ``in flight'' at any given time when the speed of light is smaller; at later times, when photons in flight represent a negligible fraction of the total number that have been emitted, the deviation disappears. The bottom panel shows the error in the ionization front radius compared to the ODE solution, normalized by the cell size. For $\chat/c = 10^{-3}$, the front lags the ODE solution by about seven cells at $0.02\,t_{\rm S}$. The lag shrinks as the front approaches the Str\"omgren radius, and falls below one cell by $t_{\rm S}$. For $\chat/c = 10^{-2}$, the front lags by about two cells at the start. This lag falls below half a cell by $0.1\,t_{\rm S}$. For $\chat/c = 10^{-1}$, the error stays below $0.6$ cells, as it does for $\chat = c$. At $2.5\,t_{\rm S}$, all runs are within $0.6$ cells of the ODE solution. This demonstrates that our implementation of the RSLA works as expected.

\subsection{RT+RSLA+Photochemistry+Hydrodynamics} \label{sec:results:rt_rsla_photochemistry_hydro}

We next test the coupling of radiation transport, photochemistry (including evolution of the temperature and temperature-dependent rate coefficients), and hydrodynamics for a realistic physical system.

\subsubsection{D-type expansion} \label{sec:results:rt_rsla_photochemistry_hydro:dtype}

Our first test of this type is the classical D-type expansion of an ionization front into a uniform medium, as described by \citet{Spitzer1978}. We continue to use the same three species (H$^0$, H$^+$, $e^-$) and single high-frequency band ($h\nu = 13.6$ to 26.0 eV) as in \autoref{sec:results:photochemistry}, and add terms describing collisional ionization, free-free and collisionally-excited line emission cooling of ionized material, and heating and cooling of neutral material by a background radiation field. In comparison to the network described in \autoref{sec:results:photochemistry}, this network is generated by \jaff and we have one additional chemical reaction, ${\rm H}^0 + e^- \to {\rm H}^+ + 2e^-$, with rate \citep{KrumholzEtAl2007HII}
\begin{align}
    \mathcal{R}_{\rm ci} &= k_{\rm ci}\,n_e\,n_{\rm H^0}, \label{eq:dtype_collisional_ionization_rate} \\
    k_{\rm ci} &= 5.84\times10^{-11}\,T_0^{1/2}\,e^{-I_{\rm H}/k_BT}\ {\rm cm^3\,s^{-1}}, \label{eq:dtype_collisional_ionization_coefficient}
\end{align}
and associated chemical cooling rate $Q_{\rm ci} = -\mathcal{R}_{\rm ci} I_{\rm H}$, and two additional terms added to $Q_{\rm S}$, giving
\begin{equation}
    Q_{\rm S} = Q_{\rm pi} + Q_{\rm ci} + Q_{\rm rec} + Q_{\rm ff-cel} + Q_{\rm KI}.
\end{equation}

Here $Q_{\rm KI}$ is net heating minus cooling rate in neutral gas and $Q_{\rm ff-cel}$ is the free-free plus collisionally-excited line cooling rate in ionized gas. We model it using the simplified prescription of \citet{KoyamaInutsuka2002}, as corrected by \citet{VazquezSemadeni2007}:
\begin{align}
    Q_{\rm KI} &= \Gamma_0 n_{\rm H^0} - \lambda_{\rm KI} n_{\rm H^0}^2 \\
    \Gamma_0 &= 2\times10^{-26}\ {\rm erg\,s^{-1}}
    \label{eq:dtype_KI_heating} \\
    \lambda_{\rm KI} &= \Gamma_0 \left(10^7 e^{-118400/(T_0+1000)} + {} \right.
    \notag \\
    & \left.
    1.4\times10^{-2}\,T_0^{1/2}e^{-92/T_0}\right)\,\mathrm{cm}^3. \label{eq:dtype_KI_cooling}
\end{align}
The positive term in $Q_{\rm KI}$ represents photoelectric heating of the ISM by the background non-ionizing radiation field, while the negative term represents cooling of the neutral ISM by [\ion{C}{2}] and Ly$\alpha$ emission. For free-free and collisionally-excited line cooling, we use:
\begin{align}
    Q_{\rm ff-cel} &= \left(\lambda_{\rm ff} + \lambda_{\rm cel}\right) n_e n_{\rm H^+} \\
    \lambda_{\rm ff} &= 1.3\times1.427\times10^{-27}\,T_0^{1/2}\,{\rm erg}\,{\rm cm}^3\,{\rm s}^{-1}
\end{align}
where the $\lambda_{\rm ff}$ is thermal bremsstrahlung cooling function with Gaunt factor 1.3, and for the collisionally-excited line cooling function we adopt \citeauthor{FrazerAndHeitsch2019}'s piecewise-powerlaw fit $\lambda_{\rm cel}=a_i T_0^{b_i}$; for reader convenience we reproduce the fit parameters in \autoref{tab:cle}. For our adopted $Q_{\rm S}$, the equilibrium temperature in fully-ionized gas (i.e., the value for which $Q_{\rm S} = 0$) is $T_{\rm i} \approx\,7808$~K.

\begin{table}
    \centering
    \caption{Piecewise powerlaw fit parameters to the CEL cooling rate $\lambda_{\rm cel}=a_iT^{b_i}$  \citep{FrazerAndHeitsch2019}}
    \label{tab:cle}
    \begin{tabular}{ccc}
        \hline
        $\log_{10}(T/{\rm K})$ & $a_i/ {\rm (erg~cm^3~s^{-1})}$ & $b_i$ \\
        \hline
        $<2$       & $3.47\times10^{-29}$ & $1.915$ \\
        $2$--$2.8$   & $2.34\times10^{-26}$ & $0.500$ \\
        $2.8$--$3.6$ & $1.11\times10^{-24}$ & $-0.099$ \\
        $3.6$--$4$   & $1.08\times10^{-32}$ & $2.127$ \\
        $4$--$4.5$   & $2.67\times10^{-30}$ & $1.529$ \\
        $4.5$--$5$   & $1.74\times10^{-24}$ & $0.237$ \\
        $5$--$6$     & $1.10\times10^{-21}$ & $-0.323$ \\
        $>6$       & $7.49\times10^{-21}$ & $-0.462$ \\
        \hline
    \end{tabular}
\end{table}

Our simulation setup consists of a single point source of ionizing photons placed at the centre of a cubic domain, with a uniform neutral hydrogen number density $n_{\rm H} = 139.9\,{\rm cm^{-3}}$ at a temperature of $37$~K, which is the equilibrium temperature produced by our network for our initial value of $n_{\rm H}$. The source emits $\dot N_\gamma = 4\times10^{46}\,{\rm phot}\;{\rm s^{-1}}$ and the simulation domain extends from $-6\,R_{\rm S}$ to $6\,R_{\rm S}$ in each dimension, where $R_{\rm S} = (3\dot{N}_\gamma/4\pi n_{\rm H}^2 \alpha_{\rm B})^{1/3}$ is the Str\"omgren radius; we evaluate the Str\"omgren radius with $\alpha_{\rm B}$ computed at the ionized equilibrium temperature $T_i$. The domain is discretized into $128^3$ cells and the reduced speed of light is set to $\chat/c = 10^{-3}$. We run the simulation for a total time of $5\,t_{\rm D}$, where $t_{\rm D} = R_{\rm S}/c_{\rm i}$ is the sound-crossing time of the Str\"omgren radius, and $c_{\rm i} = \sqrt{2 k_B T_{\rm i}/ m_{\rm H}}$ is the ionized gas isothermal sound speed; the factor of two is for pure hydrogen network, which gives a mean particle mass $0.5 m_{\rm H}$ in fully ionized gas.

Since both energy integration and hydrodynamics are active, once the initially rapid R-type ionization front approaches the Str\"omgren radius, recombinations slow the front and the overpressured ionized gas drives a shock into the neutral gas. The radius of the ionization front is then given by \citep{HosokawaInutsuka2006}
\begin{equation}
    R_{\rm I} = R_{\rm S}\left(1 + \frac{7}{4}\sqrt{\frac{4}{3}}\,\frac{t}{t_{\rm D}}\right)^{4/7}.
    \label{eq:hosokawa_inutsuka}
\end{equation}
We compare this solution with the effective ionized radius of the simulation computed from \autoref{eq:effective_ionized_radius}, taking our effective error measure to be
\begin{equation}
    \mathrm{err} = \frac{|R_{\rm I} - R_{\rm I}^{\rm ref}|}{\Delta x},
    \label{eq:D_type_error}
\end{equation}
where $R_{\rm I}$ is the simulated radius, $R_{\rm I}^{\rm ref}$ is the radius given by \autoref{eq:hosokawa_inutsuka}, $\Delta x$ is the cell size, so that $\mathrm{err} \approx 1$ is the best accuracy we can expect given our resolution.

\begin{figure}
    \centering
    \includegraphics[width=\columnwidth]{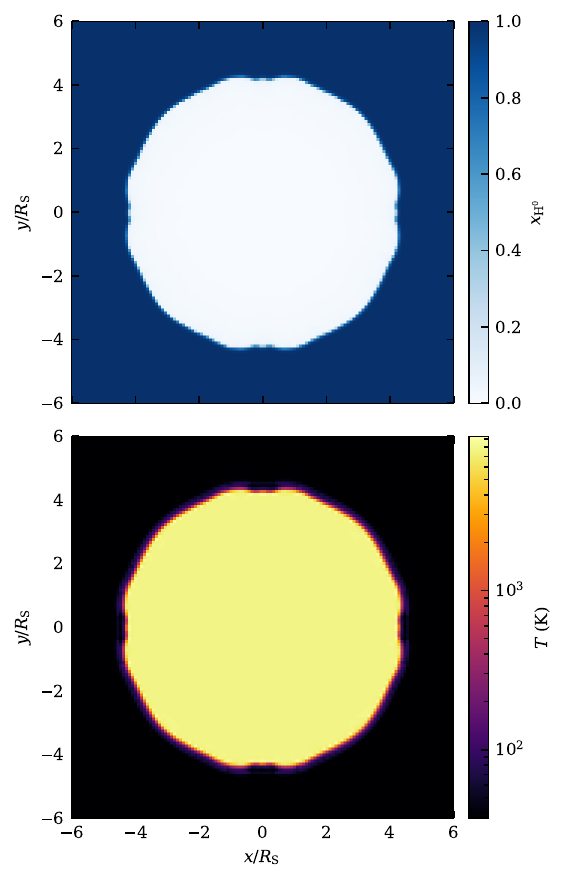}
    \caption{(Top): Snapshot of the neutral fraction of the D-type problem at $t = 5\,t_{\rm D}$ at $128^3$ resolution, in the plane $z=\Delta z/2$ just above the source. (Bottom): The same snapshot, but showing the gas temperature. The ionized gas is almost at a constant temperature of $\sim\,7785$~K, while the neutral gas sits at $\sim\,37$~K.}
    \label{fig:dtype_front_snapshot}
\end{figure}

\begin{figure}
    \centering
    \includegraphics[width=\columnwidth]{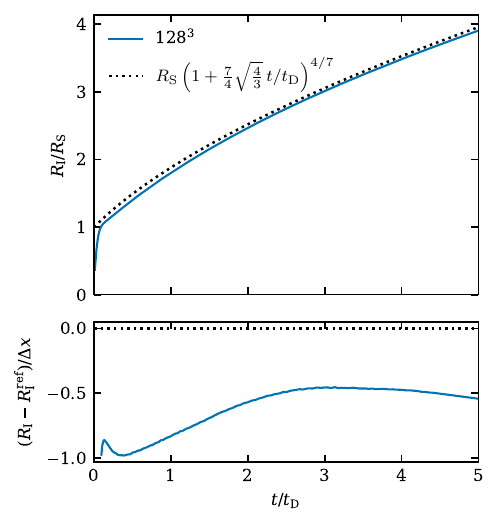}
    \caption{(Top): Effective ionized radius $R_{\rm I}$ of the D-type problem against time. The black dotted line shows the Hosokawa \& Inutsuka solution of \autoref{eq:hosokawa_inutsuka}. (Bottom): Difference between $R_{\rm I}$ and the Hosokawa \& Inutsuka solution, in units of the cell width $\Delta x$.}
    \label{fig:dtype_front_profile}
\end{figure}

Figure~\ref{fig:dtype_front_snapshot} shows the neutral fraction and the gas temperature at $t=5\,t_{\rm D}$. The ionized gas sits at $\approx7785$~K, close to its equilibrium temperature $T_{\rm i}$, and the undisturbed neutral gas stays at $\approx37$~K. The anisotropies are a consequence of finite kernel deposition of radiation. Figure~\ref{fig:dtype_front_profile} shows the effective ionized radius $R_{\rm I}$ against time. $R_{\rm I}$ follows the Hosokawa \& Inutsuka solution to within one cell. The error is largest, about one cell, at $t\approx0.4\,t_{\rm D}$, shortly after the R-type phase ends. It falls to about half a cell by $t=5\,t_{\rm D}$.

\subsubsection{Hydrogen--helium ionized region} \label{sec:results:rt_rsla_photochemistry_hydro:HII}

Our implementation can be extended to include multiple, arbitrary radiation bands and species. To demonstrate this, we run a test with a \jaff-generated three-band network, with the following bands: $[13.6, 24.59]$~eV (H$^0$-ionizing), $[24.59, 54.42]$~eV (He$^0$-ionizing), and $[54.42, 61]$~eV (He$^+$-ionizing). The network includes the following species: H$^0$, H$^+$, He$^0$, He$^+$, He$^{2+}$, and $e^-$. The reaction rates, and the heating and cooling rates are adopted from the case-B network described in Appendix E of \citet{RosdahlEtAl2013}, with a choice of $a=1$ (present day) for Compton cooling/heating. The cross-sections are calculated by \jaff based on tabulated photoionization cross-sections, and ionization heating from each band is calculated based on the photon-number-weighted average of the excess energy above the ionization threshold -- see \citet{SarkarEtAl2027} for details of how the band-averaged integrals are defined.

The simulation setup is similar to the D-type expansion test described in Section~\ref{sec:results:rt_rsla_photochemistry_hydro:dtype}, with $n_{\rm H}=139.9\,{\rm cm^{-3}}$. We add neutral helium with $n_{\rm He}=17.6\,{\rm cm^{-3}}$, so that the helium-to-hydrogen mass ratio is 1:2 -- this is not intended to be a realistic astrophysical ratio, and is instead one where the He fraction has been increased deliberately to make its effects more visible. As in that test, the source sits at the centre of the domain. It has a luminosity $\dot{N}_\gamma = [0.6, 0.35, 0.05] \times 4\times 10^{46}$ s$^{-1}$ in the three bands, i.e., the same total ionizing luminosity as in the test in \autoref{sec:results:rt_rsla_photochemistry_hydro:dtype}, split 60:35:5 between the three bands. The domain extends to $5$~pc in each dimension, and the simulation is run for $0.16$~Myr, the same duration as the D-type test.

\begin{figure*}
    \centering
    \includegraphics[width=\linewidth]{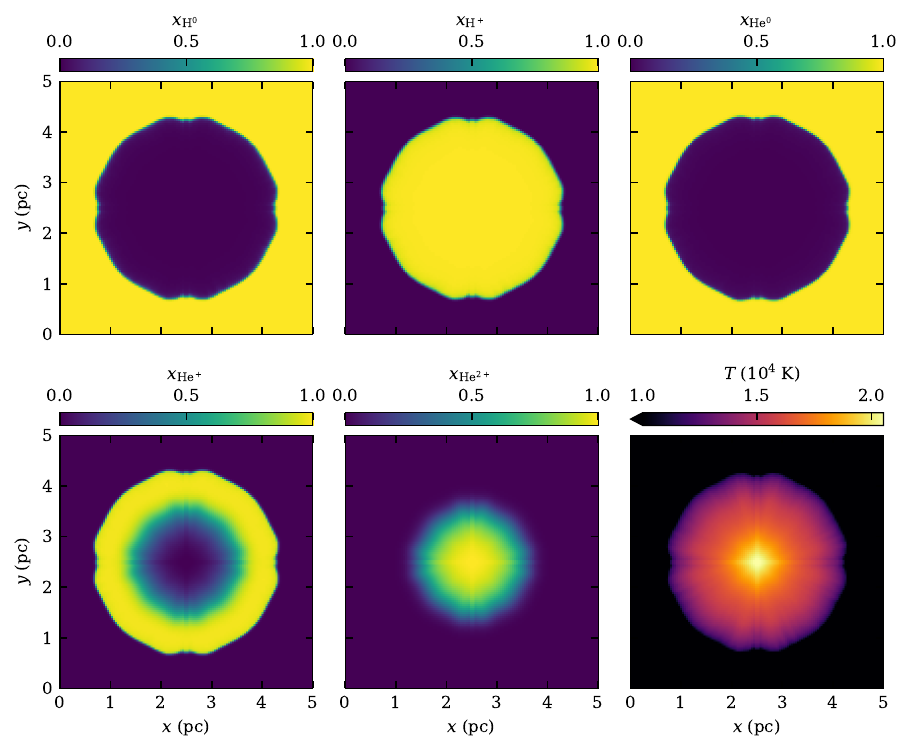}
    \caption{Neutral and ionized fractions of hydrogen and helium, and gas temperature, in the three-band network at $128^3$ resolution. Hydrogen is almost fully ionized inside $\sim1.7$\,pc, and neutral helium follows the hydrogen front closely. He$^+$ dominates the ionized region, while He$^{2+}$ is confined to the inner $\sim0.9$\,pc because only photons above $54.42$\,eV can ionize He$^+$. The ionized gas is photoheated to $\approx 1.3$--$2\times10^{4}$\,K. The He$^{2+}$ zone is hotter than the He$^{+}$ zone because of the extra energy deposited by photons above $54.42$\,eV. The temperature colour scale is linear and starts at $10^{4}$\,K. Cooler gas, including the neutral gas at $37$\,K and the narrow warm layer ahead of the front, appears black.}
    \label{fig:dtype_front_he_snapshot}
\end{figure*}

\autoref{fig:dtype_front_he_snapshot} shows a slice through the simulation domain at the end of the simulation. Hydrogen is almost completely ionized inside a radius of about $1.7$\,pc, and neutral helium follows the hydrogen front closely. Singly ionized helium is the dominant helium species over most of the ionized region, while doubly ionized helium is confined to the inner $\sim 0.9$\,pc, because only photons in the highest band (above $54.42$\,eV) can ionize He$^+$, and there are few of them. The gas inside the front is photoheated to between $\approx 1.3\times10^{4}$ and $\approx 2\times10^{4}$\,K. The inner, doubly ionized helium zone is systematically hotter than the outer, singly ionized one. This is because the hard photons above $54.42$\,eV deposit extra energy there. The neutral gas outside the front remains at its initial temperature of $37$\,K, with a narrow warm transition ahead of the front. Singly ionized helium forms a shell between the two other helium zones because He$^+$ is an intermediate state that is both created and destroyed by photoionization. The inner edge of the shell is therefore set by the balance between He$^+$ photoionization and He$^{2+}$ recombination.

\subsection{Radiation pressure-dominated dusty {\rm H}~\textsc{ii} region} \label{sec:results:rt_rsla_photochemistry_hydro_dust}

Our final test combines all the components of the method in a 3D calculation with dust and AMR. The setup consists of a point source of ionizing and optical photons placed at the centre of a uniform-density medium with dust.

\subsubsection{Photochemical network}

We track three radiation bands, namely infrared (group 1, $10^{-6}\,\rm{eV}$--$0.41\,\rm{eV}$), optical (group 2, $0.41\,\rm{eV}$--$13.6\,\rm{eV}$), and ionizing (group 3, $13.6\,\rm{eV}$--$26.0\,\rm{eV}$), with the ionizing band treated as high-frequency and the other two as low-frequency. The rest of the chemical network is the same as that used for D-type pure hydrogen test in \autoref{sec:results:rt_rsla_photochemistry_hydro:dtype}, with two changes.

First, because we are now including dust, we add continuum absorption coefficients $\chi_{0E,g} = \kappa_g \rho$ for the three radiation groups, with specific opacities
\begin{equation}
    \kappa_{(\mathrm{IR,opt,ion})} = (10^{-2}, 10^3, 10^3)\,\mathrm{cm}^2\,\mathrm{g}^{-1}
\end{equation}
in the IR, optical, and ionizing bands. We assume a gray opacity within each group, so we set the flux-mean absorption coefficients equal to the energy-mean ones, $\chi_{0F,g} = \chi_{0E,g}$. We assume that dust-gas collisional coupling is negligible, and therefore set $\Psi_{\rm gd} = 0$, so that the energy absorbed by dust in one band is perfectly re-radiated into the infrared band.

Second, because we are now tracking the optical and IR bands, we no longer treat the various cooling processes -- recombination, free-free plus collisionally-excited line emission in ionized gas, and [\ion{C}{2}] and Ly$\alpha$ emission in neutral gas -- as chemical processes, and we instead properly treat them as radiation emission processes. For free-free/collisionally-excited line and [\ion{C}{2}]/Ly$\alpha$, we assume that all the energy goes into the IR (group 1)\footnote{Properly, Ly$\alpha$ cooling of neutral gas should be radiated in the optical band. However, since our neutral material is all at temperatures $<100$ K, in practice there is negligible Ly$\alpha$ emission compared to [\ion{C}{2}] emission, and so we do not bother to make this distinction. Similarly, a significant portion of the free-free and collisionally-excited line emission of ionized gas falls in the optical band. However, this emission cannot exceed the photoheating rate of the ionized gas, which is less than $0.3\%$ of the optical luminosity of the source. It is therefore dynamically unimportant, and we also place it in the IR band. This is where its energy would eventually end up anyway, because dust absorbs optical photons and re-radiates their energy in the IR.}, and so we have
\begin{equation}
    Q_{\rm IR} = (\lambda_{\rm ff} + \lambda_{\rm cel}) n_e n_{\rm H^+} + \lambda_{\rm KI} n_{\rm H^0}^2.
\end{equation}
The term appears as part of $cG^0_{\rm IR}$, and thus contributes to the source vector $\mathsf{S}_U$ on both the gas energy and radiation energy lines, with opposite sign, representing a transfer of energy from gas internal energy to radiation energy in the IR band. There is no longer any contribution to the chemical cooling rate $Q_{\rm S}$ from these processes. For recombination, the purely chemical change in gas energy is
\begin{equation}
    Q_{\rm S, rec} = \mathcal{R}_{\rm rec} I_{\rm H},
\end{equation}
and there is a corresponding radiative recombination emission term, which we approximate as falling entirely into the optical band:
\begin{equation}
    Q_{\rm opt} = \mathcal{R}_{\rm rec} \left(I_{\rm H} + \alpha_B^{-1} \lambda_{\rm rec} k_B T\right),
\end{equation}
i.e., each recombination releases a chemical energy $I_{\rm H}$ that is added as a source term to the gas energy, but also produces radiative emission of an energy $I_{\rm H} + \alpha_B^{-1} \lambda_{\rm rec} k_B T$ at optical frequencies, which is added to the radiation energy and subtracted from the gas energy. Thus the gas loses a net amount of energy $\alpha_B^{-1} \lambda_{\rm rec} k_B T$ per recombination, exactly as in our test in \autoref{sec:results:rt_rsla_photochemistry_hydro:dtype}, but now this energy does not disappear from the system and is instead properly accounted for as going into the optical radiation field. The total chemical rate of change in the gas energy in this case simplifies to
\begin{equation}
    Q_{\rm S} = (\mathcal{R}_{\rm rec} - \mathcal{R}_{\rm pi} - \mathcal{R}_{\rm ci}) I_{\rm H} + \Gamma_0 n_{\rm H^0}.
\end{equation}
The first term here is the net change in chemical potential energy due to the net change in hydrogen ionization state, and the second term is the addition of energy to neutral gas by photoelectric heating, which we continue to treat as an external energy source.

\subsubsection{Simulation setup}

We simulate a region initially filled with uniform neutral hydrogen with number density $n_0=100\,{\rm cm^{-3}}$ at temperature $T_0=42$~K, the equilibrium temperature of the neutral gas at this density. At $t=0$ a source at the center of the domain begins emitting $\dot N_{\rm ion}=10^{48}\,{\rm s^{-1}}$ ionizing photons and $\dot N_{\rm opt}=3\times10^{50}\,{\rm s^{-1}}$ optical photons. The mean energy of the ionizing photons is $\langle h\nu\rangle_{\rm ion} = 18.5$~eV, as in \autoref{sec:results:photochemistry}. We take the mean energy of the optical photons to be the centre of the optical band, $\langle h\nu\rangle_{\rm opt} = 7.0$~eV. These parameters are chosen to provide two important properties.

First, the initial Str\"omgren sphere is marginally-opaque to dust in the optical and UV bands -- for the parameters we have chosen $R_{\rm S} = (3\dot{N}_{\rm ion}/4\pi n_{\rm H}^2 \alpha_B)^{1/3} = 1.37$ pc (evaluating $\alpha_B$ at the equilibrium ionization temperature $T_i = 7808$ K), and the optical depth across this radius in the optical and UV bands is $\tau_{\rm S} = R_{\rm S} n_{\rm H} m_{\rm H} \kappa_{\rm (opt,UV)} = 0.71$; as the sphere expands and sweeps up more material, it rapidly becomes highly-opaque. We therefore expect that the optical and UV radiation will all be absorbed, and will deposit its momentum in the expanding shell. However, once it is absorbed it will be down-converted to IR, and for the duration of our simulation the shell is always completely transparent to IR radiation, so the IR escapes the expanding shell without exerting any significant force.

Second, the momentum carried by the optical bands is dynamically significant. At the initial Str\"omgren radius, once the R-type front has reached its final radius and gas is fully ionized, the total force exerted by the ionized bubble on the neutral gas around it is $F_{\rm gas} = 4\pi R_{\rm S}^2 P_i$, where $P_i = 2 n_0 k_B T_i$ is the ionized gas pressure. (In fact the initial radius is somewhat smaller due to dust absorption, as we show below, but at the order of magnitude level this does not matter.) This can be compared to the radiation force $F_{\rm rad} = (\dot{N}_{\rm ion} \langle h\nu\rangle_{\rm ion} + \dot{N}_{\rm opt} \langle h\nu\rangle_{\rm opt})/c$; evaluating these expressions gives $F_{\rm rad}/F_{\rm gas} = 2.3$, so radiation force should measurably accelerate the expansion of the ionized region.

Our test is therefore set up to exercise the full capabilities of our method: it is a problem where we must successfully follow both the photochemistry induced by high-energy radiation and the forces exerted by low-energy, dust-reprocessed radiation in order to obtain the correct answer.

\subsubsection{Reference solution}

To measure the accuracy of our simulation, we derive the evolution equation of the ionization front radius $R_{\rm I}$ in a dusty medium with radiation pressure, using the thin shell approximation. Inside the ionized cavity, photons are absorbed by recombining neutral hydrogen and by dust. Let $S$ be the number of ionizing photons crossing a shell at radius $r$ per unit time. Then, assuming local ionization equilibrium, we have
\begin{equation}
    \frac{dS}{dr} = -4\pi r^2\alpha_B n_{\rm i}^2 - \kappa_{\rm ion}\,\rho\,S,
\end{equation}
where $\rho$ is the mass density of the gas and $n_i$ is the number density of H$^+$ and $e^-$ inside the ionized region (which are the same for our hydrogen-only network). Assuming that the gas is nearly fully ionized, we can approximate $\rho \approx n_i m_{\rm H}$, ignoring the tiny contribution from neutral hydrogen. This ODE must be solved subject to the boundary condition that $S = \dot{N}_{\rm ion}$ at $r=0$, and can be solved by making a change of variables from $r$ to $\tau = \kappa_{\rm ion} \rho r$ as the independent variable. Doing so gives the solution
\begin{align}
    S(\tau) & = \dot{N}_{\rm ion} e^{-\tau} \left\{1 - \phi \left[-2 + e^{\tau} \left(2 - 2 \tau + \tau^2\right)\right]\right\} \\
    \phi & = \frac{4 \pi \alpha_B}{\kappa_{\rm ion}^3 m_{\rm H}^3 n_i \dot{N}_{\rm ion}} \approx 8.38,
\end{align}
where for the numerical evaluation of $\phi$ we have used $n_i = n_0$. The outer radius of the ionized region is defined by the condition $S(\tau) = 0$, which requires
\begin{equation}
    \phi \left[-2 + e^{\tau} \left(2 - 2 \tau + \tau^2\right)\right] = 1.
\end{equation}
Solving this system numerically gives $\tau = 0.61$, and implies that the R-type expansion halts at the dusty Str\"omgren radius $R_{\rm SD} = 0.61/\kappa_{\rm ion} n_{\rm H,0} m_{\rm H} \approx 1.18$ pc.



Once the front reaches $R_{\rm SD}$, the ionized gas is overpressured and drives a shock into the neutral medium. The ionized gas expands and sweeps up a shell of neutral gas. The equation of motion of the shell is given by
\begin{equation}
    \ddot{R}_{\rm I} = \frac{4\pi R_{\rm I}^2 \left( P_i - P_0 \right) + L_\mathrm{abs}/c - 4\pi R_{\rm I}^2 \rho_0 \dot{R}_{\rm I}^2}{M},
    \label{eq:dusty_dtype_shell_evolution}
\end{equation}
where the first term is the pressure difference between the ionized and neutral gas, the second term is the radiation pressure from optical photons, and the third term is the inertia term of the shell that is sweeping up more mass as it moves. Here $P_0 = n_0 k_B T_0$ is the pressure of the neutral gas outside the shell, $M=(4\pi/3)\rho_0R_{\rm I}^3$ with $\rho_0 = n_0 m_{\rm H}$ is the mass of the shell, and $L_\mathrm{abs}$ is the luminosity absorbed by the shell.

We wish to integrate this ODE to find the shell radius at any given time, , starting from the initial condition $R_{\rm I}(0) = R_{\rm SD}$ and $\dot{R}_{\rm I}(0) = c_i$ where $c_i$ is the ionized gas sound speed, which in turn requires that we evaluate both $P_i$ and $L_{\rm abs}$ as a function of $R_{\rm I}$. Throughout this derivation, we assume that the ionized interiror is uniform in density and temperature, and the mass of the shell is all the gas that was initially inside it.

Define $s = n_{\rm i}/n_0$ as the density of the ionized gas relative to the ambient gas. We compute $n_i$ at given by $R_{\rm I}$ by numerically solving the system
\begin{equation}
    \phi_0 \left[-2 + e^{\tau} \left(2 - 2 \tau + \tau^2\right)\right] = s,
\end{equation}
where $\phi_0 = 8.38$ and $\tau = \kappa_{\rm ion} n_i m_{\rm H} R_{\rm I}$, and we calculate $L_\mathrm{abs}$ as
\begin{equation}
    L_\mathrm{abs} = L_\mathrm{opt}\left( 1 - e^{-\tau_\mathrm{opt}} \right) + L_\mathrm{ion}\,,
\end{equation}
where $L_{\rm opt} = \dot{N}_{\rm opt} \langle h\nu\rangle_{\rm opt}$ and similarly for $L_{\rm ion}$, and $\tau_\mathrm{opt} = \kappa_\mathrm{opt} \rho_0 R_{\rm I} \left[ (1 - s)/3 + s \right]$ with $\rho_0 = n_0 m_{\rm H}$ accounts for attenuation of optical photons first by a column of $s\rho_0R_{\rm I}$ in the ionized cavity, then a column $(1-s)\rho_0R_{\rm I}/3$ of high opacity dust in the shell. This fully specifies all the terms on the right-hand side of \autoref{eq:dusty_dtype_shell_evolution}, and allows us to integrate it numerically to obtain our reference solution.

\subsubsection{Simulation results}

We simulate the system at a base resolution of $64^3$ cells in a cubical domain of size $L = 32$ pc on a side, with two levels of refinement, giving a finest cell width of $\Delta x_{\rm min}=0.125$~pc. We refine adaptively in any cell where the neutral fraction changes by more than $0.3$ between neighboring cells. The reduced speed of light is $\chat=c/1000$, and the simulation is run for $1$~Myr.

\begin{figure}
    \centering
    \includegraphics[width=\columnwidth]{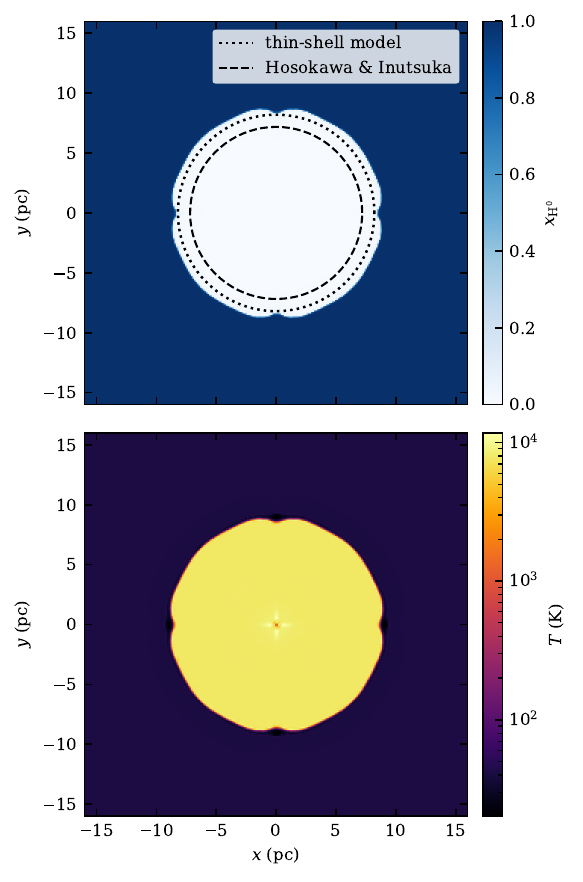}
    \caption{Neutral fraction (top) and gas temperature (bottom) of the dusty D-type test in a plane of finest-level cells. The black dotted circle on the top panel marks the thin-shell solution of \autoref{eq:dusty_dtype_shell_evolution}. For comparison, the black dashed circle marks the \citet{HosokawaInutsuka2006} solution (\autoref{eq:hosokawa_inutsuka}), which omits dust and radiation pressure. The gas in the ionized region sits near the equilibrium temperature $T_{\rm i}=7808$~K.}
    \label{fig:dtype3d_snapshot}
\end{figure}

\begin{figure}
    \centering
    \includegraphics[width=\columnwidth]{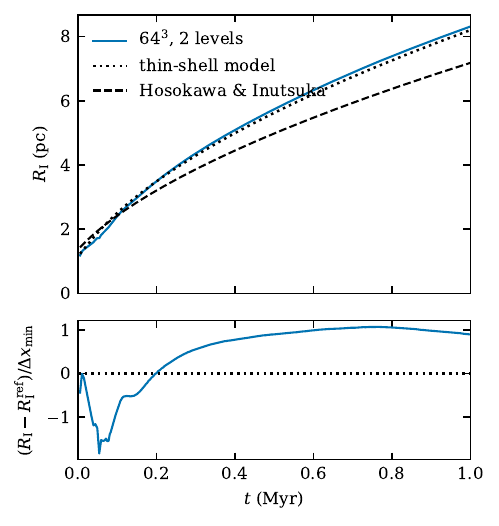}
    \caption{(Top): Effective ionized radius $R_{\rm I}$ of the dusty D-type test against time. The black dotted line shows the thin-shell solution of \autoref{eq:dusty_dtype_shell_evolution}, and the black dashed line shows the \citet{HosokawaInutsuka2006} solution of \autoref{eq:hosokawa_inutsuka}, which has neither dust nor radiation pressure. (Bottom): Difference between $R_{\rm I}$ and the thin-shell solution, in units of the finest cell width $\Delta x_{\rm min}$. The effective front radius stays within two finest cells of the thin-shell solution for the whole run.}
    \label{fig:dtype3d_radius}
\end{figure}

The top panel of Figure~\ref{fig:dtype3d_snapshot} shows the neutral fraction in a plane through the source at the end of the run. The dotted line marks the thin-shell solution of \autoref{eq:dusty_dtype_shell_evolution}, which we see is quite close to the simulation-predicted size of the ionized region. For comparison the black dashed line is the \citet{HosokawaInutsuka2006} solution (\autoref{eq:hosokawa_inutsuka}), which has neither dust nor radiation pressure, for our problem parameters. It differs substantially from the thin-shell solution we derived for the dusty region, and from the simulation, confirming that this problem is one where radiation pressure has significant effects, and that our numerical method properly captures those effects. The bottom panel shows the gas temperature. The median temperature of the ionized gas is $7813$~K, within $1\%$ of $T_{\rm i}$. The undisturbed neutral gas stays at $41.8$~K. Finally, \autoref{fig:dtype3d_radius} compares the radius $R_{\rm I}$ of the ionized region (\autoref{eq:effective_ionized_radius}) with the thin-shell solution. After the first $0.2$~Myr, the two agree to within $1.1$ finest cells ($0.13$~pc).

\section{Conclusions} \label{sec:conclusions}

We present a method for coupling non-equilibrium photochemistry to multigroup radiation hydrodynamics in the open-source, GPU-accelerated, AMR radiation-MHD code \quokka. In our method we split the radiation spectrum into low- and high-frequency groups, for which we adopt different physical approximations and numerical methods that optimize for accuracy in the different regimes typically experienced at these frequencies. Low-frequency groups interact with dust and are updated with an asymptotic-preserving IMEX scheme that recovers the free-streaming limit, the static diffusion limit, and the dynamic diffusion limit accurately. High-frequency groups that take part in photochemical reactions are transported explicitly, and we solve for the interaction of this radiation with the chemical state of the gas using a stiff ODE integrator that updates chemical and photon abundances together with a method that guarantees photon conservation. Our method uses the reduced speed of light approximation to allow for larger timesteps, which is tuned to recover the correct photoreaction and photoheating rates once the radiation field is in a quasi-steady state, while still yielding the correct approach to the diffusion limit for low-frequency groups that can come into thermal equilibrium with dust grains. The full implementation is modular, so that users can easily add more radiation groups and chemical networks.

We ran a suite of accuracy and performance tests for our implementation. The accuracy tests verify that our method produces the correct results for a wide range of radiation transport and photochemistry problems, including the Str\"omgren sphere test with and without a reduced speed of light, the D-type expansion of an \ion{H}{2} region, D-type expansion with three-band hydrogen--helium network, and expansion of a dusty \ion{H}{2} region where radiation pressure significantly accelerates the ionization front. Our tests work both with uniform and adaptive grids. In all cases the locations of ionization fronts agree with the analytic or semi-analytic solutions to within a few cells, and the ionized gas temperature is within $0.5\%$ of the expected equilibrium temperature. In the zero-dimensional test, our solution agrees with an independent reference solution to a relative error comparable to the integrator tolerance.

A very important property of our method is that the photochemistry update conserves photons by construction. 
We operator split radiaiton trasport from photochemistry, but within the photochmiestry step we update photon absorption and the chemical reactions simultaneously, in a single linear implicit solve. 
This step therefore needs no restriction on its step size beyond the error tolerance of the integrator, unlike explicit or semi-explicit schemes that sub-cycle the chemistry to limit conservation errors, and a low-order integrator with a loose tolerance of $10^{-2}$ suffices.
This makes our scheme fast: a radiation subcycle with photochemistry costs only $\approx1.6$ times as much as pure radiation transport without chemistry. 
We therefore expect our method to make non-equilibrium photochemistry extremely efficient in large GPU simulations of radiation feedback.

\section*{Acknowledgments}

The authors acknowledge support from the Australian Research Council through Laureate Fellowship FL220100020. This research was supported by the Australian Government's National Collaborative Research Infrastructure Strategy (NCRIS), with access to computational resources provided by the Pawsey Supercomputing Centre through the National Computational Merit
Allocation Scheme. We also acknowledge the assistance of Claude Opus 5.5 in coding and in refining the text of this manuscript.\\

\noindent\textit{Software:} \quokka,
          Astropy \citep{Astropy},
          NumPy \citep{Numpy},
          Matplotlib \citep{Matplotlib}

\section*{Code availability}

All simulations in this paper use the open-source \quokka code available at \url{https://github.com/quokka-astro/quokka}. The scripts for generating the figures presented in this work are available at \url{https://github.com/James471/photochem-paper-analysis}.

\bibliographystyle{aasjournal}
\bibliography{references}

\end{document}